\documentclass[aps,pra,reprint,superscriptaddress]{revtex4-2}

\usepackage{graphicx}
\usepackage{amsmath}
\usepackage{amssymb}
\usepackage{amsthm}
\usepackage{bm}
\usepackage{pgfplots}
\pgfplotsset{compat=1.16}
\usepackage[colorlinks=true,linkcolor=blue,citecolor=blue,urlcolor=blue]{hyperref}

\newtheorem{lemma}{Lemma}
\newtheorem{proposition}{Proposition}
\theoremstyle{remark}
\newtheorem{remark}{Remark}

\newcommand{\dd}{\mathrm{d}}
\newcommand{\ii}{\mathrm{i}}
\newcommand{\ee}{\mathrm{e}}
\DeclareMathOperator{\sech}{sech}
\DeclareMathOperator{\sgn}{sgn}

\newlength{\secgap}

\begin{document}

\title{$J$-matrix scattering from Gaussian-regularised delta potentials:\\
parity channels, closed-form phase shifts and the point-interaction limit}

\author{Tunde Joseph Osunmusanmi}
\email{Tunde.josunmusanmi@ku.ac.ae}
\affiliation{College of Computing and Mathematical Sciences, Department of Applied Mathematics and Sciences, Khalifa University of Science and Technology, 127788 Abu Dhabi, United Arab Emirates}

\author{Berihu Teklu}
\email{berihu.gebrehiwot@ku.ac.ae}
\affiliation{College of Computing and Mathematical Sciences, Department of Applied Mathematics and Sciences, Khalifa University of Science and Technology, 127788, Abu Dhabi, United Arab Emirates}
\affiliation{KU Research Center for Intelligent Computing, Networks and Sensing (ICONS), Khalifa University of Science and Technology, 127788, Abu Dhabi, United Arab Emirates}

\date{\today}

\begin{abstract}
We study elastic scattering in one dimension from the Gaussian-regularised delta potential $V(x)=V_\sigma(x-x_0)$, $V_\sigma(x)=g\,\ee^{-x^2/2\sigma^2}/(\sigma\sqrt{2\pi})$, with the $J$-matrix method. Because the free kinetic operator $H_0$ is even, the reference problem has two sine-like and two cosine-like solutions, one pair per parity channel. In Laguerre bases they are plain trigonometric sequences, and matching them to the asymptotic wave function gives $W_\pm=T\pm R$ from a $2\times2$ linear system; the channels are coupled only by the odd part of the potential. For even potentials the system decouples and the phase shifts follow in closed form. The transmission probabilities agree with direct integration to $4\times10^{-5}$ for the centred Gaussian, with the exact modified P\"oschl--Teller result to $6\times10^{-5}$ and, with the channels coupled, with an off-centre Gaussian to $5\times10^{-5}$. For narrow even profiles of finite fourth moment, the transmission approaches its point-interaction value linearly in the width, with a coefficient set by the mean separation of two points drawn from the profile. For the Gaussian, $\tan\delta_e=-(g/2k)[1+g\sigma/\sqrt\pi]+O(\sigma^2)$ and $\tan\delta_o=O(\sigma^2)$. The ground-state energy of the attractive well is $-(g^2/4)[1-\Lambda g\epsilon+O(\epsilon^2)]$, with $\Lambda=2/\sqrt\pi$ (Gaussian) and $1$ ($\sech^2$). To our knowledge this is the first $J$-matrix treatment of a regularised delta potential.
\end{abstract}

\maketitle

\section{Introduction}\label{sec:intro}

The delta potential $V(x)=g\,\delta(x-x_0)$ is the simplest point interaction in one dimension and a common model for
contact interactions, impurities and thin barriers \cite{Albeverio2005,Jackiw1991}. In practice the delta potential stands for the limit of a smooth potential of fixed area $g$
whose width shrinks to zero, and the choice of smooth potential is not unique. The hyperbolic (P\"oschl--Teller) profile $\sech^2$ \cite{PT1933},
a Gaussian and a Lorentzian all reduce to the same point interaction, yet they differ at finite width, both in how fast they converge and in their
tails. (For more singular point interactions the regularisation problem is much more delicate \cite{Seba1986,CheonShigehara1998,Coutinho1997};
for the delta potential itself the limit is regular.) Scattering amplitudes, bound-state energies and level shifts in confined geometries all depend on the
leading finite-width correction, so it is worth knowing its form.

Delta potentials are not only a textbook model; they appear throughout atomic, molecular and optical physics. Zero-range potentials, which go back to the Bethe--Peierls boundary condition and the Fermi pseudopotential
\cite{BethePeierls1935,HuangYang1957}, describe short-range atomic interactions when the range of the potential is much smaller than every other length scale \cite{DemkovOstrovskii1988}. In one dimension a delta interaction describes the contact interaction of ultracold atoms in a tight waveguide.
Its strength is fixed by the three-dimensional scattering length and the transverse confinement \cite{Olshanii1998} and can be tuned with Feshbach resonances \cite{Chin2010}. The Lieb--Liniger and Yang--Gaudin models \cite{LiebLiniger1963,Yang1967}, which are solvable by the Bethe ansatz, and the experimental
realisations of the Tonks--Girardeau gas \cite{Paredes2004,Kinoshita2004} are built on this interaction (for a review see Ref.~\cite{Bloch2008}).

Narrow potentials also arise as external barriers and scatterers. Tightly focused blue-detuned laser beams produce narrow repulsive barriers with an approximately Gaussian profile, and such barriers are used to probe transport and tunnelling of ultracold atoms \cite{Raman1999,EngelsAtherton2007}. Their width is set by the optical resolution and, for slow atoms, can be comparable to the
de Broglie wavelength. In waveguide quantum electrodynamics a point-like emitter acts on a single photon as a localised scatterer, and the scattering problem has the structure of one-dimensional scattering from a delta potential \cite{ShenFan2007,Roy2017}. Periodic arrays of delta potentials give the Kronig--Penney model of band structure \cite{KronigPenney1931}.

In all of these settings the delta function stands for a potential of small but finite width $\epsilon$, and the practical question is how accurate the idealisation is. Our results answer this question quantitatively. In the units of Sec.~\ref{sec:units}, the strength of a barrier is $g=2mg_{\rm phys}/\hbar^2$, so that
$g\epsilon$ is a dimensionless measure of its size, and the delta idealisation is controlled when $g\epsilon\ll1$ and $k\epsilon\ll1$. The first correction to the transmission probability is then a relative change of order $(1-|T_\delta|^2)\,g\Lambda_\rho\epsilon$, Eq.~\eqref{eq:Tsig}, where $\Lambda_\rho$ depends only on the shape of the profile and
is $2/\sqrt\pi$ for a Gaussian. Once $\Lambda_\rho$ is known, the same correction therefore applies to any smooth narrow barrier or interaction.

Tridiagonal matrix representations of the Hamiltonian offer a convenient way to approach such problems. The $J$-matrix method
\cite{HellerYamani1974a,HellerYamani1974b,YF1975,Jbook2008} splits the Hamiltonian as $H=H_0+V$, represents $H_0$ by an infinite tridiagonal
matrix in a square-integrable basis, and replaces $V$ by its projection onto the first $N$ basis functions. The scattering problem of this
model Hamiltonian can then be solved exactly. Inside the potential block one has a finite linear system; outside it the expansion coefficients satisfy
a three-term recurrence whose two independent solutions are known in closed form and carry the asymptotic information. The method grew out of atomic
collision problems \cite{HellerYamani1974b,YamaniReinhardt1975} and has been extended to relativistic scattering \cite{AlhaidariYamaniAbdelmonem2001}. The one-dimensional problem was formulated in a Hermite basis in Ref.~\cite{ABA2009}, whose Eqs.~(3.25)--(3.28) we use below.
Ismail and Koelink \cite{IsmailKoelink2011,IsmailKoelink2012} studied its mathematical structure, in particular the link with orthogonal polynomials and the
spectral theory of tridiagonal operators, and a nonlinear extension has appeared recently \cite{AlhaidariTaiwo2025JMatrix}.

The tridiagonal representation approach (TRA) of Alhaidari \cite{AlhaidariBahlouli2008,Alhaidari2017,AlhaidariBahlouli2019} is a close relative with a stronger
requirement: the whole operator $H-E$, and not just $H_0-E$, must be tridiagonal in the chosen basis. The wave equation then becomes a three-term
recurrence for the expansion coefficients, its solutions are orthogonal polynomials \cite{Szego1975,Chihara1978,Ismail2005,Koekoek2010}, and the spectrum
and scattering data follow from their properties. Only special potentials meet this requirement, which is exactly how the approach enlarges the class of
exactly solvable problems \cite{AlhaidariBahlouli2008}. It has since been applied to Meixner--Pollaczek and Wilson--Racah systems, to the design of energy
spectra, and to confined systems with a linear spectrum \cite{Taiwo2018,Taiwo2019,Taiwo2020,AlhaidariTaiwo2021,AlhaidariTaiwo2023}. A Gaussian
potential is not tridiagonal in the Laguerre bases in which the free kinetic operator is tridiagonal, so the TRA cannot be applied to it directly, and the $J$-matrix
split, with a tridiagonal $H_0$ and a localised $V$, is the right tool.

Here we apply the one-dimensional $J$-matrix method of Ref.~\cite{ABA2009} to the Gaussian-regularised delta potential, with $H_0=-\dd^2/\dd x^2$ and units $\hbar^2/2m=1$ (Sec.~\ref{sec:units}), and with Laguerre bases in place of the Hermite basis of that reference. Parity splits the basis into an even and an odd set, and in each of them $H_0$ and the overlap matrix are tridiagonal, so that the reference problem has the two sine-like and the two cosine-like solutions required by the parity of $H_0$ (Table~\ref{tab:ref}). To the best of our knowledge the $J$-matrix method has not been applied before to a regularised delta potential, and the finite-width correction to the point-interaction limit has not been worked out in the form given here. Sections~\ref{sec:units} and~\ref{sec:background} are background, included to fix notation. The new material is in Secs.~\ref{sec:J} and~\ref{sec:analytic}, supported by the numerical tests of Secs.~\ref{sec:numerics}--\ref{sec:shift}. In Sec.~\ref{sec:J} we instantiate Eqs.~(3.25)--(3.28) of Ref.~\cite{ABA2009} in Laguerre bases. The odd channel is the standard $s$-wave ($l=0$) Laguerre $J$-matrix \cite{HellerYamani1974a,YF1975}. What we add is the even channel, which is the $l=-1$ member of the same family, proofs of the matrix elements and of the identification of the four reference solutions with trigonometric sequences, the explicit $2\times2$ system for $W_\pm=T\pm R$ in these bases, Eq.~\eqref{eq:Wsys}, and, for even potentials, the explicit form of the standard phase-shift formula in terms of a single Green's-function element per channel, Eq.~\eqref{eq:tan}. In Sec.~\ref{sec:analytic}, for a general even profile with finite fourth moment, we show that scattering observables approach their point-interaction values linearly in the width, with a coefficient fixed by the mean separation of two points drawn from the profile, and we derive the matching shift of the bound-state energy. The Gaussian and the exactly solvable $\sech^2$ profile \cite{LL1977,Flugge1999,Cooper1995} are the two cases worked out. Finally, we quantify the accuracy of the method by comparison with direct numerical integration of the Schr\"odinger equation, with the exact $\sech^2$ solution and with the modified P\"oschl--Teller potential of Ref.~\cite{ABA2009}; we test the coupled-channel formulation on an off-centre Gaussian; and we discuss what the $J$-matrix method adds when an exact solution exists for a neighbouring profile (Sec.~\ref{sec:disc}). Translating the potential to $x_0$ changes only the phase of the reflection amplitude.

Section~\ref{sec:methods} describes the model and the $J$-matrix formulation, Sec.~\ref{sec:results} gives the analytic and numerical results, and Secs.~\ref{sec:disc} and~\ref{sec:concl} contain the discussion and conclusions. Proofs are in the appendices.

\vspace{\secgap}
\section{Methods}\label{sec:methods}

\subsection{Background: units, conventions and the point interaction}\label{sec:units}

This subsection collects standard material, included to fix the notation and to define the quantities computed in the rest of the paper; the parity decomposition of one-dimensional scattering and the delta-potential results are textbook results \cite{LL1977,Messiah1961,Newton1982,Taylor1972,Albeverio2005}. The new material starts in Sec.~\ref{sec:J}.

The physical Hamiltonian is $H_{\rm phys}=-(\hbar^2/2m)\,\dd^2/\dd x^2+U(x)$. Dividing by $\hbar^2/2m$ gives
\begin{equation}
  \begin{aligned}
  H&=-\frac{\dd^2}{\dd x^2}+V(x),\qquad V=\frac{2m}{\hbar^2}U,\\
  E&=k^2=\frac{2m}{\hbar^2}E_{\rm phys},
  \end{aligned}
  \label{eq:units}
\end{equation}
that is, units with $\hbar^2/2m=1$. We use this convention rather than $\hbar=m=1$, where $H=-\tfrac12\,\dd^2/\dd x^2+U$ and $E_{\rm phys}=k^2/2$,
because it removes factors of $2$ from everything that follows. The free Green's function is $-\sin(k|x-y|)/2k$, the jump condition for $V=g\delta$ is
$\psi'(0^+)-\psi'(0^-)=g\psi(0)$, the free matrices in the Laguerre basis take the simple tridiagonal form \eqref{eq:oddmat}--\eqref{eq:evenmat}, and the energy is the square of the
wavenumber. The two conventions differ only by a rescaling of the energy by $2$: if $g'$ is the strength for $\hbar=m=1$, then $g=2g'$ (in general $g=2mg_{\rm phys}/\hbar^2$), while
$k$, $\sigma$ and the amplitudes $T,R$ are unchanged and $E=2E'$.

\begin{figure*}[!t]
\centering
\begin{tikzpicture}
\begin{axis}[name=A,width=0.46\textwidth,height=0.34\textwidth,
  xlabel={$x-x_0$},ylabel={$V_\sigma(x-x_0)$},xmin=-1,xmax=1,ymin=0,ymax=17.5,
  legend style={font=\scriptsize,at={(0.97,0.55)},anchor=east},legend cell align=left,
  grid=both,grid style={gray!20},tick label style={font=\small},label style={font=\small},
  title={\small (a) Gaussian profiles, $g=2$}]
\addplot[thick,color=blue!70!black,domain=-1:1,samples=601] {2/(0.4*sqrt(2*pi))*exp(-x^2/(2*0.4^2))};
\addlegendentry{$\sigma=0.4$}
\addplot[thick,color=green!50!black,domain=-1:1,samples=601] {2/(0.2*sqrt(2*pi))*exp(-x^2/(2*0.2^2))};
\addlegendentry{$\sigma=0.2$}
\addplot[thick,color=orange!90!black,domain=-1:1,samples=601] {2/(0.1*sqrt(2*pi))*exp(-x^2/(2*0.1^2))};
\addlegendentry{$\sigma=0.1$}
\addplot[thick,color=purple,domain=-1:1,samples=601] {2/(0.05*sqrt(2*pi))*exp(-x^2/(2*0.05^2))};
\addlegendentry{$\sigma=0.05$}
\draw[->,thick,red,>=stealth] (axis cs:0,0) -- (axis cs:0,17.2);
\node[red,font=\small,anchor=west] at (axis cs:0.03,16.6) {$g\,\delta(x-x_0)$};
\end{axis}
\begin{axis}[at={(A.east)},anchor=west,xshift=1.6cm,width=0.46\textwidth,height=0.34\textwidth,
  xlabel={$x-x_0$},ylabel={$V(x-x_0)$},xmin=-0.5,xmax=0.5,ymin=0,ymax=10,
  legend style={font=\scriptsize,at={(0.97,0.95)},anchor=north east},legend cell align=left,
  grid=both,grid style={gray!20},tick label style={font=\small},label style={font=\small},
  title={\small (b) Gaussian and $\sech^2$ with equal $\Lambda\epsilon$}]
\addplot[thick,color=orange!90!black,domain=-0.5:0.5,samples=501] {2/(0.1*sqrt(2*pi))*exp(-x^2/(2*0.1^2))};
\addlegendentry{Gaussian, $\sigma=0.1$}
\addplot[thick,dashed,color=black,domain=-0.5:0.5,samples=501] {2/(2*0.112838)/(cosh(x/0.112838))^2};
\addlegendentry{$\sech^2$, $a=2\sigma/\sqrt\pi$}
\end{axis}
\end{tikzpicture}
\caption{The regularised delta potential. (a) The Gaussian potential $V_\sigma(x-x_0)$ of Eq.~\eqref{eq:V} for $g=2$ and $\sigma=0.4$, $0.2$, $0.1$ and $0.05$; the peak height is $g/(\sigma\sqrt{2\pi})$. All curves enclose the same area $g$, so that they tend to
the point interaction $g\,\delta(x-x_0)$ as $\sigma\to0$, which is drawn as the red arrow (its length is not to scale). (b) A Gaussian with $\sigma=0.1$ (solid) and the P\"oschl--Teller profile $(g/2a)\sech^2[(x-x_0)/a]$ (dashed) with $a=2\sigma/\sqrt\pi$. The two have the same area $g$
and the same mean separation $\Lambda\epsilon$ of Eq.~\eqref{eq:Lambda} (Sec.~\ref{sec:PT}); their shapes are nearly the same and differ mainly in the tails, which decay exponentially for $\sech^2$ and faster than exponentially for the Gaussian. Shifting the centre to
$x_0=\pi/2$ translates every curve rigidly along the $x$ axis.}
\label{fig:V}
\end{figure*}
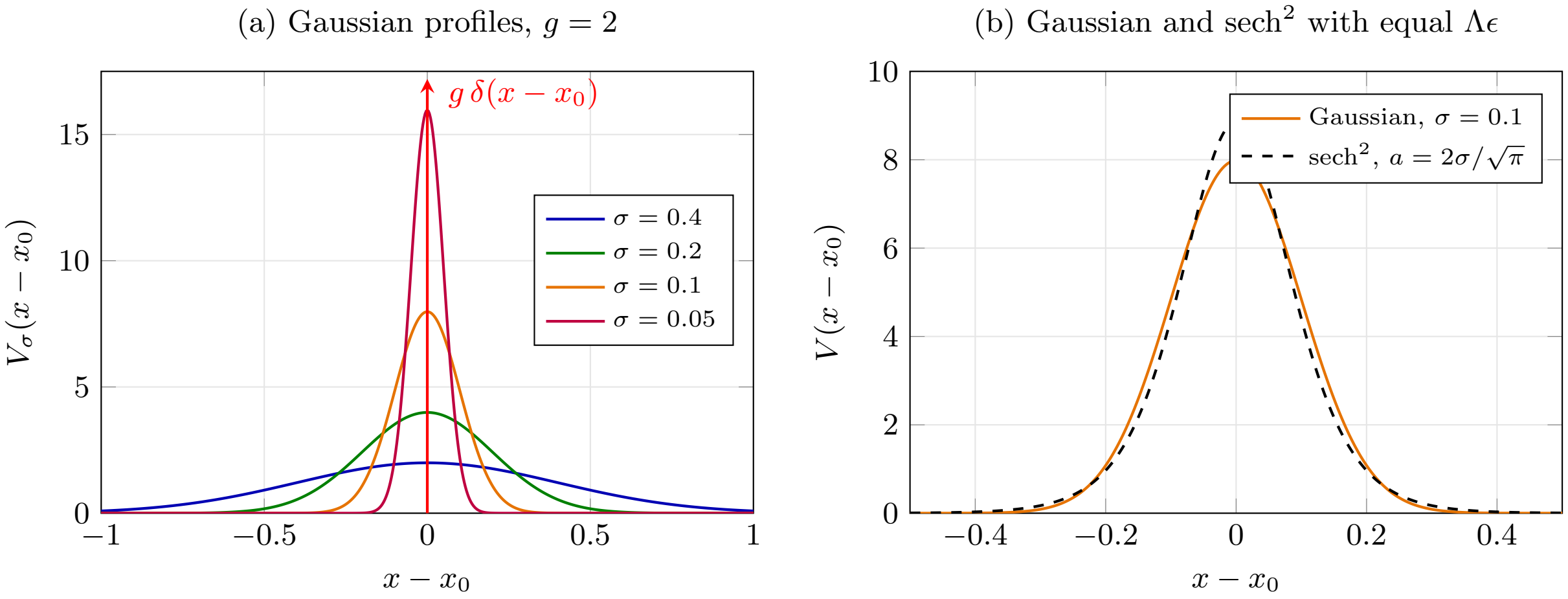

We consider
\begin{equation}
  V(x)=V_\sigma(x-x_0),\quad
  V_\sigma(x)=\frac{g}{\sigma\sqrt{2\pi}}\,\ee^{-x^2/2\sigma^2},
  \label{eq:V}
\end{equation}
so that $\int_{-\infty}^{\infty}V_\sigma\,\dd x=g$ and $g$ and $k$ have the dimension of inverse length. Figure~\ref{fig:V} shows the potential for several widths.

 Standard one-dimensional scattering
theory \cite{LL1977,Messiah1961,Newton1982,Taylor1972} gives the following. Let $\psi_0$ be the scattering solution for $x_0=0$ with
$\psi_0\to\ee^{ikx}+R_0\,\ee^{-ikx}$ as $x\to-\infty$ and $\psi_0\to T_0\,\ee^{ikx}$ as $x\to+\infty$. Then $\psi_0(x-x_0)$ solves the shifted
problem, and after division by $\ee^{-ikx_0}$ the amplitudes become
\begin{equation}
  T=T_0,\qquad R=R_0\,\ee^{2\ii kx_0}.
  \label{eq:shift}
\end{equation}
The probabilities $|T|^2$ and $|R|^2$ are therefore independent of $x_0$, and the choice $x_0=\pi/2$
rotates the phase of $R$ by $\ee^{\ii\pi k}$. We compute at $x_0=0$, where $V$ is even.

For $x_0=0$ the potential is symmetric, $V(-x)=V(x)$, so $H$ commutes with the parity operator $(\mathcal P\psi)(x)=\psi(-x)$. Solutions at a given energy $E=k^2$ can therefore be chosen
to be either even or odd, and the scattering problem on the whole line separates into two independent problems on $x\ge0$. They differ only in the boundary condition at the origin. An even solution has
$\psi_e'(0)=0$, and an odd solution has $\psi_o(0)=0$; these follow from continuity of $\psi$ and $\psi'$ at $x=0$, where $V$ is smooth, together with the parity of the solution. Each channel has its own
real phase shift. A single incident wave $\ee^{ikx}=\cos kx+\ii\sin kx$ is a sum of an even part and an odd part, which is why $T$ and $R$ in Eqs.~\eqref{eq:T} and \eqref{eq:R} are fixed by the
two phase shifts $\delta_e$ and $\delta_o$ (Appendix~\ref{app:C}). The separation is a consequence of the symmetry of the potential and does not hold for a general asymmetric potential. A potential centred at $x_0\ne0$
is symmetric about $x_0$ and not about the origin; the two channels are then coupled (Sec.~\ref{sec:J}), and Eq.~\eqref{eq:shift} provides a test of the coupled formulation (Sec.~\ref{sec:shift}). For the analytic and most of the numerical work we solve at $x_0=0$ and translate using Eq.~\eqref{eq:shift}.

For $x_0=0$ the even and odd solutions behave for $|x|\to\infty$ as
\begin{equation}
  \psi_e\to\cos\!\big(k|x|+\delta_e\big),\qquad
  \psi_o\to\sgn(x)\,\sin\!\big(k|x|+\delta_o\big).
\end{equation}
The combination whose only incident component is $\ee^{ikx}$ gives
\begin{align}
  T_0&=\tfrac12\big(\ee^{2\ii\delta_e}+\ee^{2\ii\delta_o}\big)=\ee^{\ii(\delta_e+\delta_o)}\cos(\delta_e-\delta_o),
  \label{eq:T}\\
  R_0&=\tfrac12\big(\ee^{2\ii\delta_e}-\ee^{2\ii\delta_o}\big)=\ii\,\ee^{\ii(\delta_e+\delta_o)}\sin(\delta_e-\delta_o),
  \label{eq:R}
\end{align}
so that
\begin{equation}
  |T|^2=\cos^2(\delta_e-\delta_o),\qquad |R|^2=\sin^2(\delta_e-\delta_o).
  \label{eq:TRprob}
\end{equation}
For the point interaction $V=g\,\delta(x)$ the wave function is continuous and
$\psi'(0^+)-\psi'(0^-)=g\,\psi(0)$. The odd channel is unaffected, $\delta_o=0$, and in the even channel
$-2k\sin\delta_e=g\cos\delta_e$, so that
\begin{equation}
  \begin{aligned}
  \tan\delta_e&=-\frac{g}{2k},\qquad
  T_\delta=\frac{1}{1+\ii g/2k},\\
  |T_\delta|^2&=\frac{1}{1+g^2/4k^2}.
  \end{aligned}
  \label{eq:delta}
\end{equation}
These are the limiting values for $\sigma\to0$. The odd wave function vanishes at the location of the delta function and therefore cannot feel it, so the point-interaction scattering takes place entirely in the even channel.
With $\delta_o=0$, Eq.~\eqref{eq:T} gives $T_\delta=\tfrac12(\ee^{2\ii\delta_e}+1)=\ee^{\ii\delta_e}\cos\delta_e=1/(1-\ii\tan\delta_e)$, which is the second relation above.

\subsection{The $J$-matrix method and the tridiagonal representation approach}\label{sec:background}

We first recall both schemes in their simplest form, with an orthonormal basis $\{\phi_n\}_{n\ge0}$ and $H=H_0+V$. In the $J$-matrix method $H_0$ is tridiagonal,
\begin{equation}
  (H_0)_{nm}=a_n\,\delta_{nm}+b_n\,\delta_{m,n+1}+b_{n-1}\,\delta_{m,n-1},
  \label{eq:Jmat}
\end{equation}
and the potential has finite rank in the basis, $V_{nm}=0$ whenever $n\ge N$ or $m\ge N$. Writing the eigenfunction as $\psi=\sum_nc_n\phi_n$, the equations with $n\ge N$ form the
homogeneous three-term recurrence
\begin{equation}
  b_{n-1}c_{n-1}+(a_n-E)\,c_n+b_n\,c_{n+1}=0.
  \label{eq:Jrec}
\end{equation}
Its two solutions $S_n(E)$ and $C_n(E)$ (sine-like and cosine-like) define the phase shift through the asymptotic form $c_n\propto S_n+\tan\delta\,C_n$, while the first $N$ equations form a finite
linear system that contains $V$. The TRA asks for more. Here $(H-E)_{nm}$ is tridiagonal for all $n,m$, so the recurrence \eqref{eq:Jrec}, with $V$ absorbed into $a_n$ and $b_n$, holds for every $n$,
and its solutions are orthogonal polynomials in $E$ (or in a function of $E$) whose weight function and asymptotics yield the spectrum and the scattering data. The trade-off is clear: the $J$-matrix method
accepts any localised $V$ but pays with a truncation, whereas the TRA is exact but limited to potentials that are tridiagonal in the chosen basis. Our bases are not orthonormal, so $H_0-ES$ plays the role
of the matrix in Eq.~\eqref{eq:Jmat}; the structure is otherwise unchanged.

\subsection{$J$-matrix formulation}\label{sec:J}

The reference Hamiltonian $H_0=-\dd^2/\dd x^2$ commutes with parity, so its solutions at $E=k^2$ split into an even and an odd channel \cite{ABA2009}. In each channel the $J$-matrix method uses two solutions of the reference problem. The \emph{sine-like} solution is the regular one: it solves $(H_0-E)\psi=0$ everywhere and obeys the boundary condition of its channel at the origin. The \emph{cosine-like} solution is the complementary one: it is sinusoidal, with a phase shifted by $\pi/2$ relative to the sine-like solution, only asymptotically, and it solves the reference equation everywhere except at the origin, where it has a source term. Because $H_0$ is even, the reference problem on the whole line therefore has \emph{two} sine-like solutions $S^\pm$ and \emph{two} cosine-like solutions $C^\pm$. We label the channels by $\pm$, with $+$ for the even and $-$ for the odd channel. The four solutions are collected in Table~\ref{tab:ref}.

\begin{table*}[t]
\caption{The four solutions of the reference problem $H_0=-\dd^2/\dd x^2$ at energy $E=k^2$: the two sine-like solutions $S^\pm$ (regular, exact solutions of $(H_0-E)\psi=0$) and the two cosine-like solutions $C^\pm$ (complementary, sinusoidal only asymptotically), one pair for each parity channel. The upper sign refers to the even channel, which obeys $\psi'(0)=0$, and the lower sign to the odd channel, which obeys $\psi(0)=0$. The rows ``$x\to+\infty$'' and ``$x\to-\infty$'' give the asymptotic form of each function, so that $C^+\to\pm S^-$ and $C^-\to\pm S^+$ as $x\to\pm\infty$; the cosine-like functions have a cusp ($C^+$) or a jump ($C^-$) at $x=0$, which is the source term mentioned in the text. The last row gives the expansion coefficients of the four functions in the Laguerre bases of this paper, for $n\ge1$ and with $\theta$ defined by $\tan(\theta/2)=\lambda/2k$ [Eq.~\eqref{eq:recur}]; they follow from Lemma~\ref{lem:free} and are the only input of the tails in Eq.~\eqref{eq:tails}.}
\label{tab:ref}
\footnotesize\setlength{\tabcolsep}{4pt}
\begin{ruledtabular}
\begin{tabular}{lcccc}
 & $S^+$ & $C^+$ & $S^-$ & $C^-$\\
\hline
channel & even & even & odd & odd\\
type & sine-like & cosine-like & sine-like & cosine-like\\
$x\to+\infty$ & $\cos kx$ & $\sin kx$ & $\sin kx$ & $\cos kx$\\
$x\to-\infty$ & $\cos kx$ & $-\sin kx$ & $\sin kx$ & $-\cos kx$\\
exact for all $x\ne0$ & yes & no & yes & no\\
\hline
coefficient, $s_n^\pm$ or $c_n^\pm$ & $-\cos n\theta$ & $\sin n\theta$ & $\sin(n+1)\theta$ & $-\cos(n+1)\theta$\\
\end{tabular}
\end{ruledtabular}
\end{table*}

Fix a scale $\lambda>0$ and set $y=\lambda|x|$. With the generalised Laguerre polynomials $L_n^{(\alpha)}$
\cite{Szego1975,Koekoek2010,DLMF} we define, for $y\ge0$,
\begin{align}
  \text{odd:}\ \ &\phi^-_n=\chi_n\equiv\frac{y\,\ee^{-y/2}L_n^{(1)}(y)}{n+1},\ \ n\ge0,\label{eq:oddbasis}\\
  \text{even:}\ \ &\phi^+_0=\ee^{-y/2},\quad \phi^+_n=\chi_{n-1}\ \ (n\ge1),
  \label{eq:evenbasis}
\end{align}
and, for $x\in\mathbb R$, the basis functions
\begin{equation}
  \xi^+_n(x)=\frac{\phi^+_n(\lambda|x|)}{\sqrt2},\qquad
  \xi^-_n(x)=\sgn(x)\,\frac{\phi^-_n(\lambda|x|)}{\sqrt2},
  \label{eq:xi}
\end{equation}
which are even and odd in $x$, respectively. The factor $1/\sqrt2$ makes every full-line integral of products of these functions equal to the corresponding half-line integral of $\phi^\pm_n$, so that all matrices below can be computed on $x\ge0$. The channels are then the half-line problems $\psi'(0)=0$ (even) and $\psi(0)=0$ (odd). They are independent when $V$ is even, and are coupled through the odd part of $V$ when it is not (Eq.~\eqref{eq:Vblocks}).
The even basis is the family $y^{l+1}\ee^{-y/2}L_n^{(2l+1)}(y)$ with $l=-1$, up to the sign of $\phi^+_n$ for $n\ge1$
(since $L_n^{(-1)}(y)=-(y/n)L_{n-1}^{(1)}(y)$). The function $\phi^+_0$ does not vanish at the origin, so that $\xi^+_0$ has a cusp at $x=0$; the condition $\psi'(0)=0$ is the natural
boundary condition of the quadratic form $\int(\psi'\varphi'+V\psi\varphi)\,\dd x$ and need not be imposed on the basis, and the cusp is harmless for this form.
In each channel we define, with $\phi_n=\phi_n^\pm$ for the channel in question,
\begin{equation}
  T_{nm}=\int_0^\infty\phi_n'\phi_m'\,\dd x,\quad
  S_{nm}=\int_0^\infty\phi_n\phi_m\,\dd x .
  \label{eq:matrices}
\end{equation}

\begin{lemma}[Tridiagonal structure]\label{lem:tri}
$T=\lambda\,T^{(1)}$ and $S=S^{(1)}/\lambda$, where $T^{(1)}$ and $S^{(1)}$ are tridiagonal. In the odd channel
\begin{equation}
  \begin{aligned}
  &S^{(1)}_{nn}=2,\quad S^{(1)}_{n,n\pm1}=-1,\\
  &T^{(1)}_{nn}=\tfrac12,\quad T^{(1)}_{n,n\pm1}=\tfrac14,
  \end{aligned}
  \qquad\text{i.e.}\ \ T^{(1)}=I-\tfrac14S^{(1)},
  \label{eq:oddmat}
\end{equation}
and in the even channel the same entries hold for $n,m\ge1$, with
\begin{equation}
  \begin{aligned}
  &S^{(1)}_{00}=1,\quad S^{(1)}_{01}=S^{(1)}_{10}=1,\\
  &T^{(1)}_{00}=\tfrac14,\quad T^{(1)}_{01}=T^{(1)}_{10}=-\tfrac14 .
  \end{aligned}
  \label{eq:evenmat}
\end{equation}
\end{lemma}

The matrices $S^{(1)}$ and $T^{(1)}$ are the overlap and kinetic-energy matrices of the basis functions, computed at $\lambda=1$ and rescaled to general $\lambda$. Their tridiagonal form is what makes the recurrence \eqref{eq:recur} below possible. The two channels differ only in the first row and column, because the even basis contains the extra function $\phi^+_0=\ee^{-y/2}$, which does not vanish at the origin, whereas every odd basis function does. The proof is given in Appendix~\ref{app:A}. With $E=k^2$ let
\begin{equation}
  \mu(E)=\frac{\lambda}{4}+\frac{E}{\lambda}.
  \label{eq:mu}
\end{equation}
In the odd channel $H_0-ES=\lambda I-\mu S^{(1)}$, so that in the bulk the equations
$\sum_m(H_0-ES)_{nm}c_m=0$ reduce to the three-term recurrence
\begin{equation}
  \begin{aligned}
  c_{n+1}+c_{n-1}&=2\cos\theta\;c_n,\\
  \cos\theta=\frac{4k^2-\lambda^2}{4k^2+\lambda^2},&\qquad
  \tan\frac\theta2=\frac{\lambda}{2k},
  \end{aligned}
  \label{eq:recur}
\end{equation}
with $0<\theta<\pi$. This holds for $n\ge1$ in the odd channel and for $n\ge2$ in the even channel; its solutions are
$\sin n\theta$ and $\cos n\theta$, up to a shift of $n$. This is the Chebyshev form familiar from the Laguerre
$J$-matrix with $l=0$.

\begin{lemma}[Projections of plane waves]\label{lem:proj}
For $n\ge0$,
\begin{align}
  \int_0^\infty\chi_n(x)\,\ee^{\ii kx}\,\dd x&=-\frac{\lambda\,\ee^{-\ii(n+1)\theta}}{k^2+\lambda^2/4},\label{eq:proj}\\
  \int_0^\infty\ee^{-\lambda x/2}\,\ee^{\ii kx}\,\dd x&=\frac{1}{\lambda/2-\ii k}.\nonumber
\end{align}
\end{lemma}

We say that a sequence $(c_n)$ \emph{solves the projection equations for $f$} if
$\sum_mS_{nm}c_m=\int_0^\infty\phi_nf\,\dd x$ for every $n\ge0$ (the series $\sum c_n\phi_n$ represents $f$ only in
a weak sense, since $f$ is not square integrable).

\begin{lemma}[Free-wave coefficients]\label{lem:free}
\emph{(a) Odd channel.} $c_n=\sin((n+1)\theta)$ solves the projection equations for $f=\sin kx$.
The sequence $c_n=-\cos((n+1)\theta)$ satisfies them for $f=\cos kx$ for all $n\ge1$; in row $n=0$ the left-hand side
falls short of the right-hand side by $1/\lambda$.\\
\emph{(b) Even channel.} $c_n=\sin n\theta$ ($n\ge0$, so $c_0=0$) solves the projection equations for
$f=\sin kx$, and $c_0=1$, $c_n=-\cos n\theta$ ($n\ge1$) solves them for $f=\cos kx$.
\end{lemma}

The proofs are in Appendix~\ref{app:A}. By Lemma~\ref{lem:free} the coefficients that represent the four reference solutions of Table~\ref{tab:ref} on $x>0$ are, for $n\ge1$,
\begin{align}
  \text{even:}\ \ & s^+_n=-\cos n\theta,\qquad c^+_n=\sin n\theta,
  \label{eq:refeven}\\
  \text{odd:}\ \ & s^-_n=\sin\!\big((n+1)\theta\big),\qquad c^-_n=-\cos\!\big((n+1)\theta\big),
  \label{eq:refodd}
\end{align}
with $\theta$ from Eq.~\eqref{eq:recur}: $s^\pm_n$ represent the sine-like functions $S^\pm$ and $c^\pm_n$ the cosine-like functions $C^\pm$. Only the values with $n\ge N-1\ge2$ are used below, where both sequences obey the bulk recurrence \eqref{eq:recur}, so that the defects in the first rows (Lemma~\ref{lem:free}) play no role. This is the sense in which the cosine-like solutions are not exact solutions: they differ from the sine-like ones only through the source term at the origin.

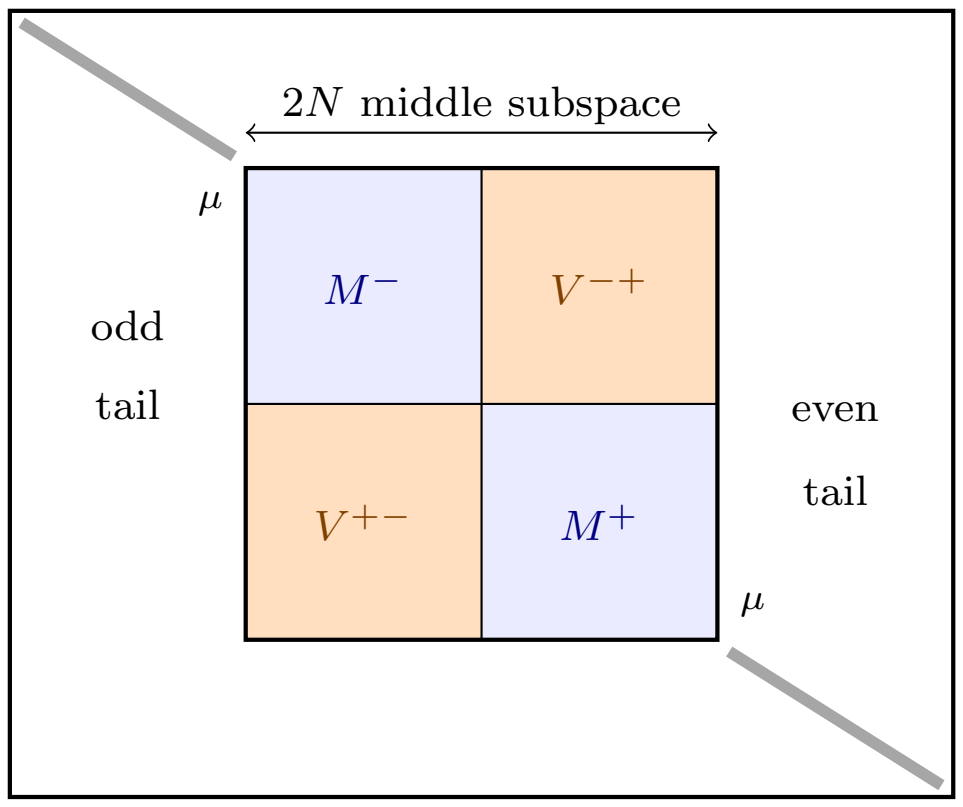
\begin{figure}[t]
\centering
\begin{tikzpicture}[x=0.52cm,y=0.52cm,font=\footnotesize]
  \fill[blue!8]   (3,5) rectangle (6,8);
  \fill[blue!8]   (6,2) rectangle (9,5);
  \fill[orange!25] (6,5) rectangle (9,8);
  \fill[orange!25] (3,2) rectangle (6,5);
  \draw[thick] (0,0) rectangle (12,10);
  \draw[thick] (3,2) rectangle (9,8);
  \draw (6,2) -- (6,8); \draw (3,5) -- (9,5);
  \draw[line width=2.2pt,gray!70] (0.15,9.85) -- (2.85,8.15);
  \draw[line width=2.2pt,gray!70] (9.15,1.85) -- (11.85,0.15);
  \node at (1.5,6.0) {odd};
  \node at (1.5,5.0) {tail};
  \node at (10.5,4.9) {even};
  \node at (10.5,3.9) {tail};
  \node[blue!50!black] at (4.5,6.5) {$M^-$};
  \node[blue!50!black] at (7.5,3.5) {$M^+$};
  \node[orange!50!black] at (7.5,6.5) {$V^{-+}$};
  \node[orange!50!black] at (4.5,3.5) {$V^{+-}$};
  \node at (6,8.8) {$2N$ middle subspace};
  \draw[<->] (3,8.45) -- (9,8.45);
  \node[font=\scriptsize] at (2.55,7.55) {$\mu$};
  \node[font=\scriptsize] at (9.45,2.45) {$\mu$};
\end{tikzpicture}
\caption{Structure of the matrix of $H-ES$ in the basis $\{\dots,\xi^-_1,\xi^-_0\,|\,\xi^+_0,\xi^+_1,\dots\}$, ordered as in Ref.~\cite{ABA2009} with the index of the odd channel reversed. The reference part $H_0-ES$ is block diagonal, because $H_0$ is even, and tridiagonal within each channel; it is drawn as the grey bands in the two tails ($n\ge N$ in the odd and in the even channel). The potential acts only in the central $2N\times2N$ block (the middle subspace). The two diagonal sub-blocks $M^\mp$ of Eq.~\eqref{eq:Mblock} (blue) contain $\lambda\hat T_\mp-(E/\lambda)\hat S_\mp$ and the \emph{even} part $V^{\mp\mp}$ of the potential; the two off-diagonal sub-blocks (orange) contain only the \emph{odd} part, $V^{-+}=(V^{+-})^{\mathsf T}$. For an even potential the orange blocks vanish and the problem splits into two independent $N\times N$ problems; for a potential with no definite parity, for instance a Gaussian centred at $x_0\ne0$, they couple the channels. The only places where the tails touch the middle subspace are the two corner elements $\mu=\lambda/4+E/\lambda$ between $n=N-1$ and $n=N$ in each channel (Eq.~\eqref{eq:finite}).}
\label{fig:blocks}
\end{figure}

We expand the scattering solution in the complete set $\{\xi^+_n\}\cup\{\xi^-_n\}$,
\begin{equation}
  \psi(x)=\sum_{n=0}^{\infty}\big[u^+_n\,\xi^+_n(x)+u^-_n\,\xi^-_n(x)\big].
  \label{eq:expand}
\end{equation}
In the $J$-matrix approximation the potential is represented by its matrix elements between the first $N$ functions of \emph{each} channel ($N\ge3$). These $2N$ functions span the \emph{middle subspace}; the functions with $n\ge N$ form the \emph{tails}, in which only $H_0$ acts. Write $V=V_{\rm e}+V_{\rm o}$ with the even and odd parts $V_{\rm e}(x)=\tfrac12[V(x)+V(-x)]$ and $V_{\rm o}(x)=\tfrac12[V(x)-V(-x)]$. Using the parity of the basis functions, the matrix elements $V^{\sigma\tau}_{nm}=\int_{-\infty}^{\infty}\xi^\sigma_nV\xi^\tau_m\,\dd x$, $0\le n,m\le N-1$, reduce to integrals over $x\ge0$,
\begin{align}
  V^{\pm\pm}_{nm}&=\int_0^\infty\phi^\pm_n\,V_{\rm e}\,\phi^\pm_m\,\dd x,\nonumber\\
  V^{+-}_{nm}&=\int_0^\infty\phi^+_n\,V_{\rm o}\,\phi^-_m\,\dd x=V^{-+}_{mn}.
  \label{eq:Vblocks}
\end{align}
The even part of the potential is therefore represented by the two diagonal blocks and its odd part by the two off-diagonal blocks (Fig.~\ref{fig:blocks}). For an even potential $V_{\rm o}=0$ and the two channels decouple. For a potential with no definite parity, such as $V_\sigma(x-x_0)$ with $x_0\ne0$, both parts are present, and the channels are coupled by $V^{+-}$. The matrix of $H-ES$ in the middle subspace is the $2N\times2N$ matrix
\begin{equation}
  M=\begin{pmatrix}M^{+}&V^{+-}\\ V^{-+}&M^{-}\end{pmatrix},\qquad
  M^{\pm}=\lambda\hat T_\pm+V^{\pm\pm}-\frac{E}{\lambda}\,\hat S_\pm ,
  \label{eq:Mblock}
\end{equation}
where $\hat S_\pm$, $\hat T_\pm$ are the matrices $S^{(1)}$, $T^{(1)}$ of Lemma~\ref{lem:tri} for the even ($+$) and odd ($-$) channel, truncated to $0\le n,m\le N-1$.

For $n\ge N$ the equations $\sum_m(H_0-ES)_{nm}u_m=0$ of each channel involve no potential, so that $u^\pm_n$ obeys the recurrence \eqref{eq:recur} for $n\ge N-1$ and is a linear combination of the two independent sequences of Table~\ref{tab:ref}:
\begin{equation}
  u^+_n=\alpha\,s^+_n+\beta\,c^+_n,\qquad u^-_n=\gamma\,s^-_n+\eta\,c^-_n,\qquad n\ge N-1 .
  \label{eq:tails}
\end{equation}
By Table~\ref{tab:ref} the wave function for $|x|\to\infty$ is then
\begin{equation}
  \psi\to\alpha\cos kx+\beta\sin k|x|+\sgn(x)\big[\gamma\sin k|x|+\eta\cos k|x|\big].
  \label{eq:psias}
\end{equation}
The scattering boundary conditions are $\psi\to T\ee^{ikx}$ for $x\to+\infty$ and $\psi\to\ee^{ikx}+R\ee^{-ikx}$ for $x\to-\infty$. Writing $\ee^{\pm ikx}=\cos kx\pm\ii\sin kx$ and comparing the coefficients of $\cos kx$ and $\sin kx$ on each side gives four equations,
\begin{align}
  x\to+\infty:&\quad \alpha+\eta=T,\quad \beta+\gamma=\ii T,\nonumber\\
  x\to-\infty:&\quad \alpha-\eta=1+R,\quad \gamma-\beta=\ii(1-R).
  \label{eq:match}
\end{align}
Introduce $W_\pm=T\pm R$. Adding and subtracting the equations gives
\begin{equation}
  \begin{aligned}
  \alpha&=\tfrac12(1+W_+), & \beta&=\tfrac{\ii}{2}(W_+-1),\\
  \gamma&=\tfrac{\ii}{2}(1+W_-), & \eta&=\tfrac12(W_--1).
  \end{aligned}
  \label{eq:abgh}
\end{equation}
Equation~\eqref{eq:tails} thus becomes linear in $W_\pm$:
\begin{equation}
  \begin{aligned}
  u^+_n&=p^+_n\,W_++q^+_n,\\
  p^+_n&=\tfrac12(s^+_n+\ii c^+_n),\qquad q^+_n=\tfrac12(s^+_n-\ii c^+_n),\\
  u^-_n&=p^-_n\,W_-+q^-_n,\\
  p^-_n&=\tfrac12(\ii s^-_n+c^-_n),\qquad q^-_n=\tfrac12(\ii s^-_n-c^-_n).
  \end{aligned}
  \label{eq:pq}
\end{equation}

The equations of the middle subspace, that is, the rows $n=0,\dots,N-1$ of both channels, read
\begin{equation}
  M\mathbf u+\mu\big(u^+_N\,\mathbf e^+_{N-1}+u^-_N\,\mathbf e^-_{N-1}\big)=0,\qquad
  \mu(E)=\frac\lambda4+\frac E\lambda ,
  \label{eq:finite}
\end{equation}
where $\mathbf u=(u^+_0,\dots,u^+_{N-1},u^-_0,\dots,u^-_{N-1})^{\mathsf T}$, $\mathbf e^\pm_{N-1}$ are the unit vectors of the last function of each channel, and the terms in $\mu$ come from the element $(H_0-ES)_{N-1,N}=-\mu\hat S_{N-1,N}=\mu$ that couples the middle subspace to the first function of the tail. Let $\mathcal G$ be the $2\times2$ matrix of boundary elements of the Green's function $M^{-1}$ of the middle subspace,
\begin{equation}
  \mathcal G_{\sigma\tau}=\big[M^{-1}\big]_{(\sigma,N-1),(\tau,N-1)},\qquad\sigma,\tau=\pm ,
  \label{eq:Gbd}
\end{equation}
so that $\mathcal G_{++}$ and $\mathcal G_{--}$ belong to the even and odd channel and $\mathcal G_{+-}=\mathcal G_{-+}$ describes their coupling.

\begin{proposition}[Scattering amplitudes]\label{prop:W}
For any short-range potential in the $J$-matrix approximation, the amplitudes $W_\pm=T\pm R$ are the solution of the $2\times2$ linear system
\begin{equation}
  \sum_{\tau=\pm}A_{\sigma\tau}\,W_\tau=-b_\sigma,\qquad\sigma=\pm,
  \label{eq:Wsys}
\end{equation}
with the coefficients
\begin{equation}
  \begin{aligned}
  A_{\sigma\tau}&=p^\tau_{N-1}\,\delta_{\sigma\tau}+\mu\,\mathcal G_{\sigma\tau}\,p^\tau_N,\\
  b_\sigma&=q^\sigma_{N-1}+\mu\sum_{\tau=\pm}\mathcal G_{\sigma\tau}\,q^\tau_N,
  \end{aligned}
  \label{eq:Wcoef}
\end{equation}
that is, written out,
\begin{equation}
  \begin{aligned}
  &\big(p^+_{N-1}+\mu\mathcal G_{++}p^+_N\big)W_++\mu\mathcal G_{+-}p^-_N\,W_-=-b_+,\\
  &\mu\mathcal G_{-+}p^+_N\,W_++\big(p^-_{N-1}+\mu\mathcal G_{--}p^-_N\big)W_-=-b_-.
  \end{aligned}
\end{equation}
where $p^\pm_n$ and $q^\pm_n$ are given by Eq.~\eqref{eq:pq}. The amplitudes $T$ and $R$ follow from
\begin{equation}
  T=\tfrac12(W_++W_-),\qquad R=\tfrac12(W_+-W_-).
  \label{eq:TRW}
\end{equation}
\end{proposition}

\begin{proof}[Derivation]
Equation~\eqref{eq:finite} gives $\mathbf u=-\mu\,M^{-1}\big(u^+_N\mathbf e^+_{N-1}+u^-_N\mathbf e^-_{N-1}\big)$. Taking the components $(+,N-1)$ and $(-,N-1)$,
\begin{equation}
  u^\sigma_{N-1}=-\mu\sum_{\tau=\pm}\mathcal G_{\sigma\tau}\,u^\tau_N,\qquad\sigma=\pm .
\end{equation}
Insert $u^\pm_{N-1}$ and $u^\pm_N$ from Eq.~\eqref{eq:pq}. The two equations are linear in $W_+$ and $W_-$, and collecting the terms in $W_\pm$ on the left and the remaining terms on the right gives Eq.~\eqref{eq:Wsys}. Equation~\eqref{eq:TRW} is the definition of $W_\pm$.
\end{proof}

The system \eqref{eq:Wsys} corresponds to Eqs.~(3.25) and (3.26) of Ref.~\cite{ABA2009}. For an even potential their Eq.~(3.28) gives $W_\pm=\pm\ee^{2\ii\theta_\pm}$, so that our $W_-=\ee^{2\ii\delta_{\rm o}}$ corresponds to $\theta_-=\delta_{\rm o}+\pi/2$ (mod $\pi$), and $\theta_+=\delta_{\rm e}$.

\begin{proposition}[Even potentials: phase shifts]\label{prop:phase}
If $V$ is even, then $V^{+-}=0$ and $\mathcal G_{+-}=0$, the system \eqref{eq:Wsys} decouples, and $W_\pm=\ee^{2\ii\delta_\pm}$ with $\delta_+=\delta_{\rm e}$ and $\delta_-=\delta_{\rm o}$ the phase shifts of the even and odd channel. Writing $G^\pm_N=\mathcal G_{\pm\pm}$ and, as in the standard $J$-matrix treatment, $c_n\propto a_n+t\,b_n$ for the tail coefficients of a wave with phase shift $\delta$ and $t=\tan\delta$, one finds
\begin{align}
  \tan\delta_\pm&=-\,\frac{a^\pm_{N-1}+\mu\,G^\pm_N\,a^\pm_N}{b^\pm_{N-1}+\mu\,G^\pm_N\,b^\pm_N},
  \label{eq:tan}\\
  \text{even:}\ \ & a_n=\cos n\theta,\ \ b_n=\sin n\theta,
  \label{eq:asymeven}\\
  \text{odd:}\ \ & a_n=\sin\!\big((n+1)\theta\big),\ \ b_n=-\cos\!\big((n+1)\theta\big),
  \label{eq:asymodd}
\end{align}
and $T$, $R$ follow from Eqs.~\eqref{eq:T} and \eqref{eq:R}.
\end{proposition}

\begin{proof}[Derivation of Eq.~\eqref{eq:tan}]
For $\mathcal G_{+-}=0$ the two rows of Eq.~\eqref{eq:Wsys} are independent. With $G=G^+_N$ the first row reads $W_+\,(p^+_{N-1}+\mu Gp^+_N)=-(q^+_{N-1}+\mu Gq^+_N)$. Use $s^+_n=-a_n$ and $c^+_n=b_n$ from Eqs.~\eqref{eq:refeven} and \eqref{eq:asymeven}, and put $A=a_{N-1}+\mu Ga_N$ and $B=b_{N-1}+\mu Gb_N$. Then $p^+_{N-1}+\mu Gp^+_N=\tfrac12(-A+\ii B)$ and $q^+_{N-1}+\mu Gq^+_N=\tfrac12(-A-\ii B)$, so that $W_+=-(A+\ii B)/(A-\ii B)$. With $t=-A/B$ this is $W_+=(\ii-t)/(\ii+t)=\ee^{2\ii\delta_+}$ for $t=\tan\delta_+$, which is Eq.~\eqref{eq:tan}. In the odd channel $s^-_n=a_n$, $c^-_n=b_n$ by Eqs.~\eqref{eq:refodd} and \eqref{eq:asymodd}, the same steps give $W_-=(1+\ii t)/(1-\ii t)=\ee^{2\ii\delta_-}$ with $t=-A/B$, and again Eq.~\eqref{eq:tan}. Finally $T=\tfrac12(W_++W_-)$ and $R=\tfrac12(W_+-W_-)$ are Eqs.~\eqref{eq:T} and \eqref{eq:R}.
\end{proof}

\begin{remark}
That the tail coefficients of a wave with phase shift $\delta$ are proportional to $a_n+t\,b_n$ with $t=\tan\delta$ is the central result of $J$-matrix theory
\cite{HellerYamani1974a,YF1975,Jbook2008}; here it follows from Lemma~\ref{lem:free} and the matching conditions \eqref{eq:match}, because $\cos(kx+\delta)\propto\cos kx-t\sin kx$ (even) and $\sin(kx+\delta)\propto\sin kx+t\cos kx$ (odd). The truncation of the potential to the middle subspace is the only approximation. Equation~\eqref{eq:tan} is algebraically equivalent to solving the linear system \eqref{eq:finite} directly, and for a general potential the closed form is Eq.~\eqref{eq:Wsys}. We checked the resulting amplitudes against direct integration (Secs.~\ref{sec:numerics}--\ref{sec:shift}).
\end{remark}

\subsection{Computational details}\label{sec:comp}
The only potential-specific input is the set of blocks $V^{\sigma\tau}_{nm}$ of Eq.~\eqref{eq:Vblocks}. For the Gaussian these are integrals of
$y^p\,\ee^{-y}\,\ee^{-y^2/2(\lambda\sigma)^2}$ and can be written with the complementary error function \cite{AbramowitzStegun1964,DLMF,GradshteynRyzhik2007}, but evaluation by
expanding the Laguerre polynomials in monomials is ill-conditioned at large $N$. We evaluated the blocks by quadrature of the Laguerre functions on $[0,X]$, with $X=12\sigma$ for the centred Gaussian (the omitted tail being of order $\ee^{-72}$), $X=40a$ for the $\sech^2$ profile of width $a$, $X=9$ for the modified P\"oschl--Teller potential of Eq.~\eqref{eq:PTmod} with $\eta=2$, and $X=x_0+12\sigma$ for the off-centre Gaussian. For the centred profiles of Secs.~\ref{sec:numerics}--\ref{sec:PT} we used adaptive
Gauss--Kronrod quadrature (relative tolerance $10^{-12}$), and for the calculations of Secs.~\ref{sec:PTmod} and~\ref{sec:shift} a Gauss--Legendre rule with $6000$ nodes; the two rules reproduce the entries of Tables~\ref{tab:conv}, \ref{tab:T}, \ref{tab:PT} and \ref{tab:PTJM} to the printed digits. The scale is parametrised as $\lambda=c/\sigma$ (or $c/a$, $c/\eta$ for the other profiles). Reference phase shifts for the centred profiles were obtained by
integrating $u''=(V-k^2)u$ from $x=0$ with $u(0)=0,\,u'(0)=1$ (odd) or $u(0)=1,\,u'(0)=0$ (even) and matching
$(u,u')$ at $x=30$ to $\sin(kx+\delta_{\rm o})$ or $\cos(kx+\delta_{\rm e})$ (relative tolerance $10^{-11}$). For the potentials of Secs.~\ref{sec:PTmod} and~\ref{sec:shift}, which need not be even, we integrated $\psi''=(V-k^2)\psi$ from $x=L$, with $\psi=\ee^{ikx}$ there, back to $x=-L$ with the fourth-order Runge--Kutta method (step $4\times10^{-4}$; halving the step changed $T$ and $R$ by less than $10^{-11}$ in a test with the centred Gaussian of $\sigma=0.2$), and read $T$ and $R$ from the coefficients of $\ee^{\pm ikx}$ at $x=-L$; here $L$ is at least $2$ length units beyond the support of the potential. Bound-state energies of the
attractive well were obtained by finite differences on $[-12,12]$ with grid spacing $h\le5\times10^{-3}$.

Every $J$-matrix number in this paper comes from the same sequence of steps.
(i) Fix the scale $\lambda$ and the block size $N$.
(ii) Compute the potential blocks $V^{++}$, $V^{--}$ and $V^{+-}$ of Eq.~\eqref{eq:Vblocks} by quadrature; for an even potential $V^{+-}=0$.
(iii) Form $M$ of Eq.~\eqref{eq:Mblock} with $E=k^2$, using Eqs.~\eqref{eq:oddmat} and \eqref{eq:evenmat}, and obtain the angle $\theta$ from Eq.~\eqref{eq:recur}.
(iv) Invert $M$ and take the boundary elements $\mathcal G_{\sigma\tau}$ of Eq.~\eqref{eq:Gbd}.
(v) Solve the $2\times2$ system \eqref{eq:Wsys}, with $\mu$ from Eq.~\eqref{eq:finite} and the sequences of Eqs.~\eqref{eq:refeven} and \eqref{eq:refodd}, for $W_\pm$, and form $T$ and $R$ from Eq.~\eqref{eq:TRW}. For an even potential this is equivalent to computing $\tan\delta_{\rm e}$ and $\tan\delta_{\rm o}$ from Eq.~\eqref{eq:tan} and then $|T|^2=\cos^2(\delta_{\rm e}-\delta_{\rm o})$, Eq.~\eqref{eq:TRprob}.
The curves of Fig.~\ref{fig:T} are Eq.~\eqref{eq:TRprob} evaluated with Eq.~\eqref{eq:tan} on a grid of $k$ from $0.1$ to $4$ in steps of $0.1$, and the $J$-matrix entries of Tables~\ref{tab:conv}, \ref{tab:T}, \ref{tab:PT} and \ref{tab:PTJM} are produced in the same way. No other
$J$-matrix formula is used.

\section{Results}\label{sec:results}

\subsection{Analytic results: the small-width expansion}\label{sec:analytic}

We consider a general family of regularisations
\begin{equation}
  V_\epsilon(x)=\frac{g}{\epsilon}\,\rho\!\Big(\frac{x}{\epsilon}\Big),
  \label{eq:profile}
\end{equation}
where $\rho$ is an even probability density, $\rho\ge0$, $\int\rho=1$, with finite moments up to order four, and with second moment $m_2=\int u^2\rho\,\dd u$. The Gaussian is $\rho(u)=\ee^{-u^2/2}/\sqrt{2\pi}$ with $\epsilon=\sigma$ and $m_2=1$, and the
P\"oschl--Teller profile is $\rho(u)=\tfrac12\sech^2u$ with $\epsilon=a$ and $m_2=\pi^2/12$. The relevant length is the mean separation of
two independent points drawn from $\rho$,
\begin{align}
  \Lambda_\rho&=\iint\rho(u)\rho(v)\,|u-v|\,\dd u\,\dd v\nonumber\\
  &=2\int_{-\infty}^{\infty}F(u)\big[1-F(u)\big]\dd u,
  \label{eq:Lambda}
\end{align}
where $F$ is the distribution function of $\rho$ (Appendix~\ref{app:B}). One finds
\begin{equation}
  \Lambda_{\rm Gauss}=\frac{2}{\sqrt\pi},\qquad \Lambda_{\sech^2}=1 .
  \label{eq:Lambdavalues}
\end{equation}

Let $\psi$ be the even or odd scattering solution. With the standing-wave Green's function
$-\sin(k|x-y|)/2k$ of $-\partial_x^2-k^2$ \cite{MorseFeshbach1953,Newton1982},
\begin{equation}
  \psi(x)=\psi^{(0)}(x)+\frac1{2k}\int_{-\infty}^{\infty}\sin(k|x-y|)\,V(y)\,\psi(y)\,\dd y,
  \label{eq:LS}
\end{equation}
with $\psi^{(0)}=\cos kx$ (even) or $\sin kx$ (odd). Letting $x\to+\infty$ and using the parity of $V$ and $\psi$ gives
the exact identities
\begin{align}
  \tan\delta_e&=-\frac1{2k}\int\cos(ky)\,V(y)\,\psi_e(y)\,\dd y,\nonumber\\
  \tan\delta_o&=-\frac1{2k}\int\sin(ky)\,V(y)\,\psi_o(y)\,\dd y .
  \label{eq:tanint}
\end{align}

\begin{proposition}[Small-width expansion]\label{prop:born}
For fixed $g$ and $k$ and $\epsilon\to0$, the potential \eqref{eq:profile} has
\begin{align}
  \tan\delta_e&=-\frac{g}{2k}\Big[1+\frac{g\Lambda_\rho}{2}\,\epsilon\Big]+O(\epsilon^2),
  \label{eq:borne}\\
  \tan\delta_o&=-\frac{g\,k\,m_2}{2}\,\epsilon^2+O(\epsilon^3),
  \label{eq:borno}
\end{align}
and consequently
\begin{equation}
  |T|^2=|T_\delta|^2\Big[1-\big(1-|T_\delta|^2\big)\,g\Lambda_\rho\,\epsilon\Big]+O(\epsilon^2).
  \label{eq:Tsig}
\end{equation}
\end{proposition}

The even channel carries the leading correction, whereas the odd channel is suppressed to $O(\epsilon^2)$. An odd wave function vanishes at the centre of the potential, $\psi_o\simeq ky$ for small $y$, so it samples the potential only through the weight $\sin^2(ky)\simeq k^2y^2$, and this small factor gives $\int V\sin^2(ky)\,\dd y=gk^2m_2\epsilon^2+O(\epsilon^4)$. An even wave function has $\psi_e(0)\ne0$ and probes the full area $g$.
The proof is in Appendix~\ref{app:B}. For the Gaussian, Eq.~\eqref{eq:borne} reads $\tan\delta_e=-(g/2k)[1+g\sigma/\sqrt\pi]+O(\sigma^2)$. The delta limit of a scattering quantity is therefore approached
linearly in the width. The linear term comes from the second-order term of the Lippmann--Schwinger series, which probes the profile through $|y-y'|$, and it contrasts with the quadratic convergence of the sifting integral
$\int V_\epsilon f\,\dd x$ for smooth $f$.

For the attractive potential $V=-V_\epsilon$ with $g>0$ the same method gives, for the ground (even) state,
\begin{align}
  \kappa_0&=\frac g2\Big[1-\frac{g\Lambda_\rho}{2}\epsilon+O(\epsilon^2)\Big],\nonumber\\
  E_0&=-\kappa_0^2=-\frac{g^2}{4}\Big[1-g\Lambda_\rho\,\epsilon+O(\epsilon^2)\Big],
  \label{eq:E0}
\end{align}
compared with the point-interaction value $E_\delta=-g^2/4$ (Appendix~\ref{app:B}). For the Gaussian this is
$E_0=-(g^2/4)[1-2g\sigma/\sqrt\pi+O(\sigma^2)]$.

\subsection{Numerical validation}\label{sec:numerics}
Unless stated otherwise $g=2$ and $\lambda=1.6/\sigma$. For $\sigma\in\{0.4,\,0.2,\,0.1,\,0.05\}$ and
$k=0.5,\,1.0,\dots,4.0$, with $N=80$, the largest deviation of
$|T|^2$ from the reference integration is $1.5\times10^{-5}$, $8.8\times10^{-6}$, $2.7\times10^{-5}$ and
$3.4\times10^{-5}$, respectively. For these centred potentials unitarity, $|T|^2+|R|^2=1$, holds exactly by construction of
Eq.~\eqref{eq:TRprob}. The closed form \eqref{eq:tan} and the direct solution of the linear system \eqref{eq:finite} agree to
relative differences below $10^{-13}$ for identical potential blocks.

\subsection{Convergence in $N$ and $\lambda$}
Table~\ref{tab:conv} lists $|\tan\delta^{\rm JM}-\tan\delta^{\rm ref}|$ for $\sigma=0.2$, $k=1$. The error stays below $10^{-3}$ throughout. For $\lambda\sigma\ge1.6$ it falls as $N$ grows. At $\lambda\sigma=0.8$ it is
already small at $N=20$ but levels off at a few $10^{-5}$ and fluctuates; we attribute this to quadrature resolution and the conditioning of $M$ rather than to truncation. We have no rigorous convergence rate, and since the behaviour
is not monotone, $(\lambda,N)$ should be scanned as in the table.

\begin{table}[t]
\caption{Accuracy of the $J$-matrix phase shift as a function of the block size $N$ and the dimensionless scale $\lambda\sigma$. Each entry is the absolute difference between $\tan\delta$ from Eq.~\eqref{eq:tan} and the reference value from direct numerical integration of the Schr\"odinger equation
(Sec.~\ref{sec:comp}), for the Gaussian potential with $g=2$, $\sigma=0.2$ and $k=1$, in the even and odd channels. The error stays below $10^{-3}$ throughout; for $\lambda\sigma\ge1.6$ it decreases with $N$, while for $\lambda\sigma=0.8$ it is small already at $N=20$ but levels off at a few $10^{-5}$ without a monotone trend.}
\label{tab:conv}
\footnotesize\setlength{\tabcolsep}{3pt}
\begin{ruledtabular}
\begin{tabular}{llcccc}
channel & $\lambda\sigma$ & $N=20$ & $N=40$ & $N=80$ & $N=120$\\
\hline
even & 0.8 & $8.4\times10^{-5}$ & $3.5\times10^{-5}$ & $9.2\times10^{-5}$ & $7.1\times10^{-5}$\\
even & 1.6 & $6.8\times10^{-4}$ & $3.9\times10^{-4}$ & $1.4\times10^{-4}$ & $1.7\times10^{-5}$\\
even & 3.2 & $8.6\times10^{-4}$ & $4.9\times10^{-4}$ & $2.2\times10^{-4}$ & $8.4\times10^{-5}$\\
odd  & 0.8 & $5.9\times10^{-5}$ & $8.5\times10^{-6}$ & $2.6\times10^{-5}$ & $2.7\times10^{-5}$\\
odd  & 1.6 & $1.8\times10^{-4}$ & $1.2\times10^{-4}$ & $6.0\times10^{-5}$ & $1.3\times10^{-5}$\\
odd  & 3.2 & $6.0\times10^{-4}$ & $7.9\times10^{-5}$ & $6.9\times10^{-5}$ & $4.5\times10^{-5}$\\
\end{tabular}
\end{ruledtabular}
\end{table}

\subsection{Approach to the point-interaction limit}
\begin{figure}[t]
\centering
\begin{tikzpicture}
\begin{axis}[width=\columnwidth,height=0.72\columnwidth,
  xlabel={$k$},ylabel={$|T|^2$},xmin=0,xmax=4,ymin=0,ymax=1.02,
  legend style={font=\scriptsize,at={(0.97,0.05)},anchor=south east},
  legend cell align=left,grid=both,grid style={gray!20},
  tick label style={font=\small},label style={font=\small}]
\addplot[thick,color=blue!70!black,mark=none] coordinates {(0.1,0.00429) (0.2,0.01727) (0.3,0.03915) (0.4,0.07024) (0.5,0.11077) (0.6,0.16079) (0.7,0.21992) (0.8,0.28712) (0.9,0.36070) (1.0,0.43826) (1.1,0.51690) (1.2,0.59353) (1.3,0.66538) (1.4,0.73025) (1.5,0.78677) (1.6,0.83452) (1.7,0.87369) (1.8,0.90502) (1.9,0.92954) (2.0,0.94837) (2.1,0.96259) (2.2,0.97316) (2.3,0.98093) (2.4,0.98657) (2.5,0.99062) (2.6,0.99350) (2.7,0.99554) (2.8,0.99696) (2.9,0.99794) (3.0,0.99862) (3.1,0.99908) (3.2,0.99939) (3.3,0.99960) (3.4,0.99974) (3.5,0.99983) (3.6,0.99989) (3.7,0.99993) (3.8,0.99995) (3.9,0.99997) (4.0,0.99998)};
\addlegendentry{$\sigma=0.4$}
\addplot[thick,color=green!50!black,mark=none] coordinates {(0.1,0.00643) (0.2,0.02536) (0.3,0.05571) (0.4,0.09584) (0.5,0.14380) (0.6,0.19745) (0.7,0.25465) (0.8,0.31350) (0.9,0.37238) (1.0,0.43000) (1.1,0.48531) (1.2,0.53760) (1.3,0.58645) (1.4,0.63162) (1.5,0.67303) (1.6,0.71072) (1.7,0.74479) (1.8,0.77544) (1.9,0.80289) (2.0,0.82737) (2.1,0.84914) (2.2,0.86842) (2.3,0.88547) (2.4,0.90049) (2.5,0.91370) (2.6,0.92529) (2.7,0.93543) (2.8,0.94430) (2.9,0.95204) (3.0,0.95877) (3.1,0.96462) (3.2,0.96969) (3.3,0.97408) (3.4,0.97788) (3.5,0.98115) (3.6,0.98397) (3.7,0.98639) (3.8,0.98847) (3.9,0.99025) (4.0,0.99177)};
\addlegendentry{$\sigma=0.2$}
\addplot[thick,color=orange!90!black,mark=none] coordinates {(0.1,0.00795) (0.2,0.03108) (0.3,0.06748) (0.4,0.11426) (0.5,0.16820) (0.6,0.22632) (0.7,0.28580) (0.8,0.34455) (0.9,0.40117) (1.0,0.45449) (1.1,0.50407) (1.2,0.54971) (1.3,0.59127) (1.4,0.62905) (1.5,0.66319) (1.6,0.69395) (1.7,0.72173) (1.8,0.74668) (1.9,0.76918) (2.0,0.78946) (2.1,0.80771) (2.2,0.82423) (2.3,0.83913) (2.4,0.85262) (2.5,0.86486) (2.6,0.87595) (2.7,0.88605) (2.8,0.89522) (2.9,0.90360) (3.0,0.91123) (3.1,0.91821) (3.2,0.92460) (3.3,0.93044) (3.4,0.93582) (3.5,0.94073) (3.6,0.94526) (3.7,0.94941) (3.8,0.95325) (3.9,0.95677) (4.0,0.96003)};
\addlegendentry{$\sigma=0.1$}
\addplot[thick,color=purple,mark=none] coordinates {(0.1,0.00885) (0.2,0.03456) (0.3,0.07454) (0.4,0.12531) (0.5,0.18310) (0.6,0.24417) (0.7,0.30566) (0.8,0.36548) (0.9,0.42201) (1.0,0.47450) (1.1,0.52270) (1.2,0.56638) (1.3,0.60575) (1.4,0.64120) (1.5,0.67292) (1.6,0.70128) (1.7,0.72673) (1.8,0.74949) (1.9,0.76986) (2.0,0.78819) (2.1,0.80468) (2.2,0.81950) (2.3,0.83290) (2.4,0.84505) (2.5,0.85602) (2.6,0.86600) (2.7,0.87512) (2.8,0.88340) (2.9,0.89098) (3.0,0.89795) (3.1,0.90432) (3.2,0.91018) (3.3,0.91559) (3.4,0.92058) (3.5,0.92518) (3.6,0.92946) (3.7,0.93343) (3.8,0.93710) (3.9,0.94052) (4.0,0.94371)};
\addlegendentry{$\sigma=0.05$}
\addplot[thick,dashed,color=red,mark=none] coordinates {(0.1,0.00990) (0.2,0.03846) (0.3,0.08257) (0.4,0.13793) (0.5,0.20000) (0.6,0.26471) (0.7,0.32886) (0.8,0.39024) (0.9,0.44751) (1.0,0.50000) (1.1,0.54751) (1.2,0.59016) (1.3,0.62825) (1.4,0.66216) (1.5,0.69231) (1.6,0.71910) (1.7,0.74293) (1.8,0.76415) (1.9,0.78308) (2.0,0.80000) (2.1,0.81516) (2.2,0.82877) (2.3,0.84102) (2.4,0.85207) (2.5,0.86207) (2.6,0.87113) (2.7,0.87937) (2.8,0.88688) (2.9,0.89373) (3.0,0.90000) (3.1,0.90575) (3.2,0.91103) (3.3,0.91590) (3.4,0.92038) (3.5,0.92453) (3.6,0.92837) (3.7,0.93193) (3.8,0.93523) (3.9,0.93831) (4.0,0.94118)};
\addlegendentry{$\delta$ potential}
\end{axis}
\end{tikzpicture}
\caption{Transmission probability $|T|^2$ as a function of the wavenumber $k$ for the Gaussian potential with $g=2$ and $\sigma=0.4$, $0.2$, $0.1$, $0.05$ (solid curves), and for the point interaction, Eq.~\eqref{eq:delta} (dashed). The solid curves are $J$-matrix results: for each $k$ on a grid from
$0.1$ to $4$ in steps of $0.1$, $\tan\delta_e$ and $\tan\delta_o$ were obtained from the closed form Eq.~\eqref{eq:tan} in the even and odd channels ($N=80$, $\lambda\sigma=1.6$), and combined through $|T|^2=\cos^2(\delta_e-\delta_o)$, Eq.~\eqref{eq:TRprob}. As the width decreases the curves approach the dashed
point-interaction curve; the approach is not monotone at fixed $k$ when $k\sigma$ is not small (Sec.~\ref{sec:results}). Agreement with direct numerical integration of the Schr\"odinger equation is better than $4\times10^{-5}$ at every tested $k$ (Sec.~\ref{sec:numerics}).}
\label{fig:T}
\end{figure}
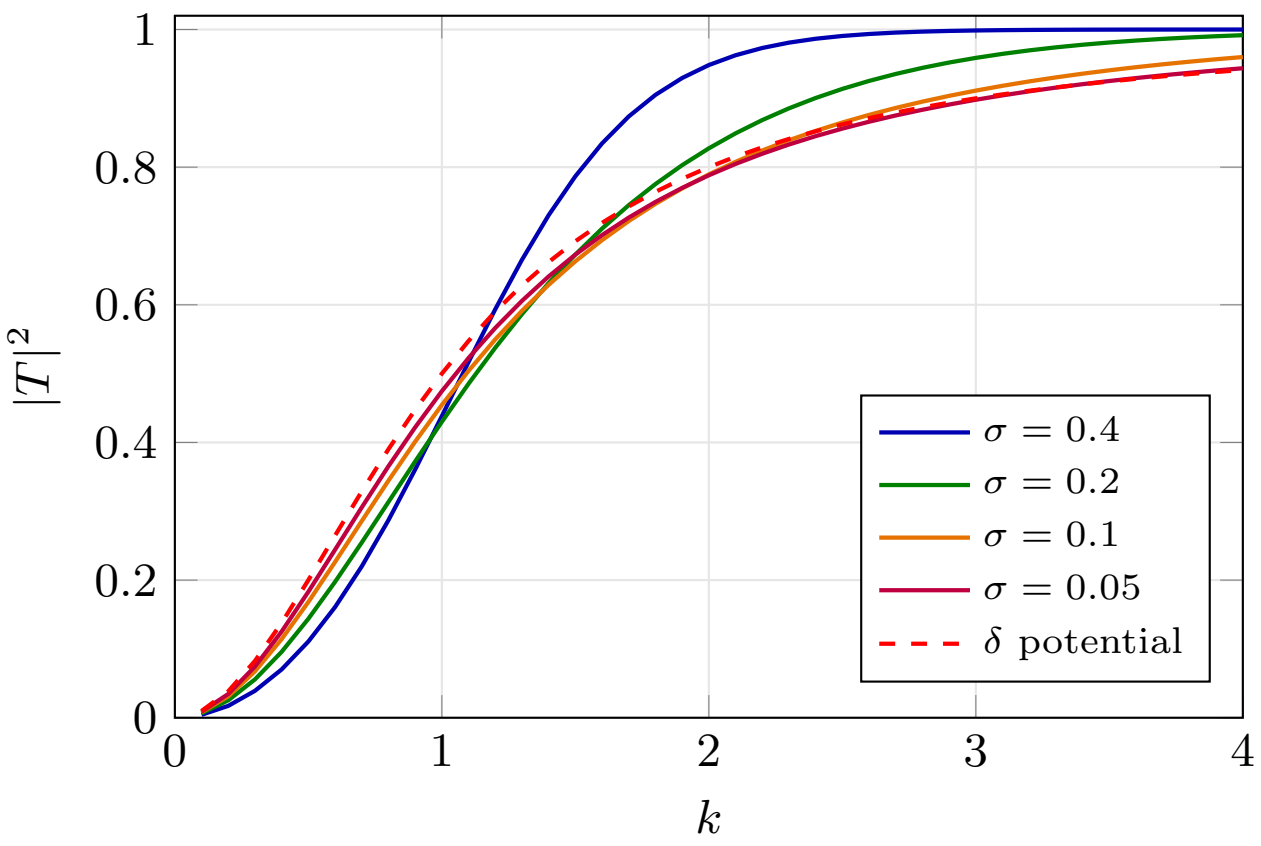

Figure~\ref{fig:T} shows $|T|^2(k)$ for four widths together with the point-interaction result \eqref{eq:delta}; the $J$-matrix curves are Eq.~\eqref{eq:TRprob} with the channel phase shifts from Eq.~\eqref{eq:tan}. The transmission tends to $|T_\delta|^2$ as $\sigma\to0$, but at fixed $k$ the approach is not monotone unless
$k\sigma$ is small. For $\sigma=0.4$, for example, $|T|^2$ lies below $|T_\delta|^2$ at low $k$ and above it for $k\gtrsim1.2$: a broad barrier of the same area has a lower peak and becomes more transparent at higher energy.
Representative values are given in Table~\ref{tab:T}.

\begin{table}[t]
\caption{Transmission probability $|T|^2$ for the Gaussian potential with $g=2$ at four wavenumbers (rows) and four widths (columns), obtained from Eqs.~\eqref{eq:tan} and \eqref{eq:TRprob} with $N=80$ and $\lambda\sigma=1.6$, together with the point-interaction value
$1/(1+g^2/4k^2)$ of Eq.~\eqref{eq:delta} (last column). The entries are a subset of the data plotted in Fig.~\ref{fig:T}. They approach the last column as $\sigma\to0$; at fixed $k$ the approach need not be monotone (for example at $k=2$ and $3$ the broadest potential transmits more than the
point interaction).}
\label{tab:T}
\footnotesize\setlength{\tabcolsep}{3pt}
\begin{ruledtabular}
\begin{tabular}{lccccc}
$k$ & $\sigma=0.4$ & $\sigma=0.2$ & $\sigma=0.1$ & $\sigma=0.05$ & $\delta$ pot.\\
\hline
0.5 & 0.1108 & 0.1438 & 0.1682 & 0.1831 & 0.2000\\
1.0 & 0.4383 & 0.4300 & 0.4545 & 0.4745 & 0.5000\\
2.0 & 0.9484 & 0.8274 & 0.7895 & 0.7882 & 0.8000\\
3.0 & 0.9986 & 0.9588 & 0.9112 & 0.8979 & 0.9000\\
\end{tabular}
\end{ruledtabular}
\end{table}

\subsection{Check of the small-width expansion}
Table~\ref{tab:born} compares the even-channel $\tan\delta_e$ from direct integration with Eq.~\eqref{eq:borne} for the Gaussian. The difference
decreases by a factor close to $4$ per halving of $\sigma$ (at $k=1$: $2.8$ and $3.6$), consistent with the $O(\sigma^2)$
remainder. Table~\ref{tab:bound} gives the same test for the bound-state energy \eqref{eq:E0}; the difference falls by
factors $3.3$ and $3.5$.

\begin{table}[t]
\caption{Test of the small-width expansion in the even channel for the Gaussian potential with $g=2$. For each width $\sigma$ and wavenumber $k$ the table lists $\tan\delta_e$ from direct numerical integration of the Schr\"odinger equation (``exact''), the two-term expansion of Eq.~\eqref{eq:borne} with
$\Lambda=2/\sqrt\pi$, i.e.\ $-(g/2k)[1+g\sigma/\sqrt\pi]$, and the difference (exact minus expansion). The point-interaction value is $-g/2k=-2$ at $k=0.5$ and $-1$ at $k=1$. The difference falls by a factor close to $4$ when $\sigma$ is halved, as expected for an $O(\sigma^2)$ remainder.}
\label{tab:born}
\begin{ruledtabular}
\begin{tabular}{llccc}
$\sigma$ & $k$ & exact & Eq.~\eqref{eq:borne} & diff.\\
\hline
0.2  & 0.5 & $-2.56971$ & $-2.45135$ & $-0.11836$\\
0.1  & 0.5 & $-2.25200$ & $-2.22568$ & $-0.02632$\\
0.05 & 0.5 & $-2.11908$ & $-2.11284$ & $-0.00624$\\
0.2  & 1.0 & $-1.23571$ & $-1.22568$ & $-0.01003$\\
0.1  & 1.0 & $-1.11641$ & $-1.11284$ & $-0.00357$\\
0.05 & 1.0 & $-1.05742$ & $-1.05642$ & $-0.00100$\\
\end{tabular}
\end{ruledtabular}
\end{table}

\begin{table}[t]
\caption{Test of the bound-state expansion for the attractive Gaussian well $V=-V_\sigma$ with $g=2$, for which the point-interaction energy is $E_\delta=-g^2/4=-1$ (units $\hbar^2/2m=1$). The second column is the ground-state energy from a finite-difference diagonalisation on $[-12,12]$ with
grid spacing $h\le5\times10^{-3}$; the third column is the two-term expansion of Eq.~\eqref{eq:E0} with $\Lambda=2/\sqrt\pi$, $-(g^2/4)[1-2g\sigma/\sqrt\pi]$; the last column is the difference. The difference falls by factors of about $3.3$ and $3.5$ when $\sigma$ is halved, consistent with an $O(\sigma^2)$ remainder.}
\label{tab:bound}
\begin{ruledtabular}
\begin{tabular}{lccc}
$\sigma$ & numerical $E_0$ & Eq.~\eqref{eq:E0} & diff.\\
\hline
0.2  & $-0.70371$ & $-0.54865$ & $-0.15506$\\
0.1  & $-0.82176$ & $-0.77432$ & $-0.04744$\\
0.05 & $-0.90054$ & $-0.88716$ & $-0.01338$\\
\end{tabular}
\end{ruledtabular}
\end{table}

\subsection{Comparison with the exactly solvable $\sech^2$ profile}\label{sec:PT}
For $V(x)=(g/2a)\,\sech^2(x/a)$ the transmission probability is known exactly \cite{LL1977,Flugge1999}. In the present units and for $2ga<1$,
\begin{equation}
  |T|^2_{\rm PT}=\frac{\sinh^2(\pi ka)}{\sinh^2(\pi ka)+\cos^2\!\big[\tfrac\pi2\sqrt{1-2ga}\,\big]} .
  \label{eq:TPT}
\end{equation}
We checked Eq.~\eqref{eq:TPT} against direct integration ($a=0.2$ and $0.1$, $k=0.5,1,2$); the two agree to better than $10^{-10}$.
Expanding for small $a$ with $\cos[\tfrac\pi2\sqrt{1-2ga}]=\tfrac\pi2ga\,(1+\tfrac12ga)+O(a^3)$ gives
\begin{align}
  |T|^2_{\rm PT}&=\frac{1}{1+(g^2/4k^2)(1+ga)}+O(a^2)\nonumber\\
  &=|T_\delta|^2\big[1-(1-|T_\delta|^2)\,ga\big]+O(a^2),
\end{align}
which is Eq.~\eqref{eq:Tsig} with $\Lambda_{\sech^2}=1$. This confirms Proposition~\ref{prop:born} analytically for a second profile. The P\"oschl--Teller well is exactly solvable
because it is shape invariant \cite{Cooper1995}; its bound-state energy is $E_0=-\lambda_{\rm PT}^2/a^2$ with $\lambda_{\rm PT}(\lambda_{\rm PT}+1)=ga/2$, i.e.\ $E_0=E_\delta[1-ga+O(a^2)]$ with $E_\delta=-g^2/4$, in agreement with Eq.~\eqref{eq:E0} for $\Lambda=1$.
Table~\ref{tab:PT} compares the exact $\sech^2$ transmission with the $J$-matrix result for a Gaussian whose width is matched to have the same mean separation,
$\Lambda_{\rm Gauss}\sigma=\Lambda_{\sech^2}a$, i.e.\ $\sigma=\sqrt\pi\,a/2$. The two profiles agree far more closely than either does with the delta limit, and their difference falls as $a^2$, as Proposition~\ref{prop:born} predicts: at this order the mean separation, not the detailed
shape, controls the correction.

\begin{table}[t]
\caption{Comparison of the exact $\sech^2$ profile with the Gaussian profile of the same area and mean separation, for $g=2$. Columns: the width $a$ and wavenumber $k$; $|T|^2$ for the profile $(g/2a)\sech^2(x/a)$ from the exact formula Eq.~\eqref{eq:TPT}; $|T|^2$ for a Gaussian with $\sigma=\sqrt\pi\,a/2$, so that $\Lambda_{\rm Gauss}\sigma=\Lambda_{\sech^2}a$, computed by the $J$-matrix method ($N=80$,
$\lambda\sigma=1.6$, Eqs.~\eqref{eq:tan} and \eqref{eq:TRprob}); the linear formula Eq.~\eqref{eq:Tsig} with $\Lambda=1$; and the point-interaction value Eq.~\eqref{eq:delta}. The two profiles agree far better with each other than with the point interaction, and their difference falls by about a factor $4$ when $a$ is halved,
showing that at this order only the mean separation matters.}
\label{tab:PT}
\footnotesize\setlength{\tabcolsep}{3pt}
\begin{ruledtabular}
\begin{tabular}{llcccc}
$a$ & $k$ & $\sech^2$ exact & Gauss.\ ($J$) & Eq.~\eqref{eq:Tsig} & $\delta$ pot.\\
\hline
0.2  & 0.5 & 0.14899 & 0.14882 & 0.13600 & 0.20000\\
0.2  & 1.0 & 0.43557 & 0.43379 & 0.40000 & 0.50000\\
0.2  & 2.0 & 0.81734 & 0.81531 & 0.73600 & 0.80000\\
0.1  & 0.5 & 0.17147 & 0.17145 & 0.16800 & 0.20000\\
0.1  & 1.0 & 0.45899 & 0.45862 & 0.45000 & 0.50000\\
0.1  & 2.0 & 0.78902 & 0.78800 & 0.76800 & 0.80000\\
0.05 & 0.5 & 0.18490 & 0.18488 & 0.18400 & 0.20000\\
0.05 & 1.0 & 0.47725 & 0.47717 & 0.47500 & 0.50000\\
0.05 & 2.0 & 0.78915 & 0.78890 & 0.78400 & 0.80000\\
\end{tabular}
\end{ruledtabular}
\end{table}

To test the $J$-matrix machinery itself against an exact result, we applied it unchanged to $V=(g/2a)\,\sech^2(x/a)$, replacing only the potential block $V_{nm}$ (quadrature on $[0,40a]$, $N=80$, $\lambda a=1.6$, $g=2$). Table~\ref{tab:PTJM} gives the largest deviation of $|T|^2$ from the exact
Eq.~\eqref{eq:TPT} over $k=0.5,1.0,\dots,4.0$. It is at most $3.1\times10^{-5}$, the same level as for the Gaussian against direct integration (Sec.~\ref{sec:numerics}).

\begin{table}[t]
\caption{Accuracy of the $J$-matrix method for the exactly solvable $\sech^2$ profile $V=(g/2a)\,\sech^2(x/a)$ with $g=2$. For each width $a$ the table gives $2ga$ (the exact formula \eqref{eq:TPT} requires $2ga<1$) and the largest absolute difference between the
$J$-matrix transmission probability, computed from Eqs.~\eqref{eq:tan} and \eqref{eq:TRprob} with $N=80$ and $\lambda a=1.6$, and the exact Eq.~\eqref{eq:TPT}, taken over $k=0.5,1.0,\dots,4.0$. The only change from the Gaussian calculation is the potential block $V_{nm}$.}
\label{tab:PTJM}
\begin{ruledtabular}
\begin{tabular}{lcc}
$a$ & $2ga$ & $\max_k\,\big||T|^2_{J}-|T|^2_{\rm PT}\big|$\\
\hline
0.2  & 0.8 & $8.5\times10^{-6}$\\
0.1  & 0.4 & $2.5\times10^{-5}$\\
0.05 & 0.2 & $3.1\times10^{-5}$\\
\end{tabular}
\end{ruledtabular}
\end{table}

\subsection{Modified P\"oschl--Teller potential}\label{sec:PTmod}
As a test of the complete formulation we use the modified hyperbolic P\"oschl--Teller potential of Eq.~(4.1) of Ref.~\cite{ABA2009}, $V(x)=-\tfrac12\eta^2\nu(\nu-1)\sech^2(\eta x)$ in units $\hbar=m=1$. In the units $\hbar^2/2m=1$ of this paper the potential is multiplied by $2$ and $E=k^2$, so that
\begin{equation}
  V(x)=-\eta^2\,\nu(\nu-1)\,\sech^2(\eta x).
  \label{eq:PTmod}
\end{equation}
It is a well for $\nu>1$ and a barrier for $0<\nu<1$, and it is even, so that the two channels decouple. Its transmission and reflection probabilities are known exactly \cite{LL1977,Flugge1999,ABA2009},
\begin{equation}
  \begin{aligned}
  |T|^2&=\frac{p^2}{1+p^2},\qquad |R|^2=\frac1{1+p^2},\\
  p&=\frac{\sinh(\pi k/\eta)}{\sin(\nu\pi)},
  \end{aligned}
  \label{eq:PTmodexact}
\end{equation}
which is Eq.~\eqref{eq:TPT} with $a=1/\eta$ and $2ga=-4\nu(\nu-1)$, because then $\cos^2[\tfrac\pi2\sqrt{1-2ga}\,]=\sin^2\nu\pi$. We checked Eq.~\eqref{eq:PTmodexact} against direct integration at four wavenumbers for $\nu=5/2$ (agreement better than $10^{-12}$). All $J$-matrix results of this subsection are for $\eta=2$, $N=120$ and $\lambda=1.6\,\eta$.

\begin{figure}[t]
\centering
\begin{tikzpicture}
\begin{axis}[width=\columnwidth,height=0.72\columnwidth,
  xlabel={$E/\eta^2=k^2/2\eta^2$},ylabel={$|T|^2,\ |R|^2$},xmin=0,xmax=0.5,ymin=0,ymax=1.02,
  legend style={font=\scriptsize,at={(0.97,0.55)},anchor=east},legend cell align=left,
  grid=both,grid style={gray!20},tick label style={font=\small},label style={font=\small}]
\addplot[thick,color=blue!70!black,mark=none] coordinates {(0.0050,0.09257) (0.0100,0.17410) (0.0200,0.31010) (0.0300,0.41814) (0.0400,0.50504) (0.0500,0.57580) (0.0600,0.63403) (0.0700,0.68234) (0.0800,0.72276) (0.0900,0.75682) (0.1000,0.78572) (0.1100,0.81047) (0.1200,0.83167) (0.1300,0.85001) (0.1400,0.86590) (0.1500,0.87975) (0.1600,0.89187) (0.1700,0.90251) (0.1800,0.91189) (0.1900,0.92019) (0.2000,0.92755) (0.2100,0.93410) (0.2200,0.93994) (0.2300,0.94515) (0.2400,0.94982) (0.2500,0.95404) (0.2600,0.95784) (0.2700,0.96125) (0.2800,0.96433) (0.2900,0.96715) (0.3000,0.96968) (0.3100,0.97198) (0.3200,0.97411) (0.3300,0.97600) (0.3400,0.97778) (0.3500,0.97936) (0.3600,0.98084) (0.3700,0.98218) (0.3800,0.98342) (0.3900,0.98456) (0.4000,0.98561) (0.4100,0.98656) (0.4200,0.98747) (0.4300,0.98827) (0.4400,0.98905) (0.4500,0.98973) (0.4600,0.99040) (0.4700,0.99100) (0.4800,0.99154) (0.4900,0.99209) (0.5000,0.99255)};
\addlegendentry{$|T|^2$, $J$-matrix}
\addplot[thick,color=red!80!black,mark=none] coordinates {(0.0050,0.90743) (0.0100,0.82590) (0.0200,0.68990) (0.0300,0.58186) (0.0400,0.49496) (0.0500,0.42420) (0.0600,0.36597) (0.0700,0.31766) (0.0800,0.27724) (0.0900,0.24318) (0.1000,0.21428) (0.1100,0.18953) (0.1200,0.16833) (0.1300,0.14999) (0.1400,0.13410) (0.1500,0.12025) (0.1600,0.10813) (0.1700,0.09749) (0.1800,0.08811) (0.1900,0.07981) (0.2000,0.07245) (0.2100,0.06590) (0.2200,0.06006) (0.2300,0.05485) (0.2400,0.05018) (0.2500,0.04596) (0.2600,0.04216) (0.2700,0.03875) (0.2800,0.03567) (0.2900,0.03285) (0.3000,0.03032) (0.3100,0.02802) (0.3200,0.02589) (0.3300,0.02400) (0.3400,0.02222) (0.3500,0.02064) (0.3600,0.01916) (0.3700,0.01782) (0.3800,0.01658) (0.3900,0.01544) (0.4000,0.01439) (0.4100,0.01344) (0.4200,0.01253) (0.4300,0.01173) (0.4400,0.01095) (0.4500,0.01027) (0.4600,0.00960) (0.4700,0.00900) (0.4800,0.00846) (0.4900,0.00791) (0.5000,0.00745)};
\addlegendentry{$|R|^2$, $J$-matrix}
\addplot[thick,dashed,color=black,mark=none] coordinates {(0,0) (0.0050,0.09255) (0.0100,0.17405) (0.0200,0.31013) (0.0300,0.41816) (0.0400,0.50508) (0.0500,0.57583) (0.0600,0.63401) (0.0700,0.68231) (0.0800,0.72273) (0.0900,0.75681) (0.1000,0.78574) (0.1100,0.81045) (0.1200,0.83168) (0.1300,0.85000) (0.1400,0.86590) (0.1500,0.87975) (0.1600,0.89187) (0.1700,0.90251) (0.1800,0.91189) (0.1900,0.92019) (0.2000,0.92755) (0.2100,0.93409) (0.2200,0.93993) (0.2300,0.94515) (0.2400,0.94983) (0.2500,0.95404) (0.2600,0.95783) (0.2700,0.96125) (0.2800,0.96434) (0.2900,0.96714) (0.3000,0.96968) (0.3100,0.97199) (0.3200,0.97410) (0.3300,0.97601) (0.3400,0.97777) (0.3500,0.97937) (0.3600,0.98084) (0.3700,0.98218) (0.3800,0.98342) (0.3900,0.98456) (0.4000,0.98560) (0.4100,0.98657) (0.4200,0.98746) (0.4300,0.98828) (0.4400,0.98904) (0.4500,0.98974) (0.4600,0.99039) (0.4700,0.99100) (0.4800,0.99156) (0.4900,0.99207) (0.5000,0.99256)};
\addlegendentry{exact}
\addplot[thick,dashed,color=black,mark=none,forget plot] coordinates {(0,1) (0.0050,0.90745) (0.0100,0.82595) (0.0200,0.68987) (0.0300,0.58184) (0.0400,0.49492) (0.0500,0.42417) (0.0600,0.36599) (0.0700,0.31769) (0.0800,0.27727) (0.0900,0.24319) (0.1000,0.21426) (0.1100,0.18955) (0.1200,0.16832) (0.1300,0.15000) (0.1400,0.13410) (0.1500,0.12025) (0.1600,0.10813) (0.1700,0.09749) (0.1800,0.08811) (0.1900,0.07981) (0.2000,0.07245) (0.2100,0.06591) (0.2200,0.06007) (0.2300,0.05485) (0.2400,0.05017) (0.2500,0.04596) (0.2600,0.04217) (0.2700,0.03875) (0.2800,0.03566) (0.2900,0.03286) (0.3000,0.03032) (0.3100,0.02801) (0.3200,0.02590) (0.3300,0.02399) (0.3400,0.02223) (0.3500,0.02063) (0.3600,0.01916) (0.3700,0.01782) (0.3800,0.01658) (0.3900,0.01544) (0.4000,0.01440) (0.4100,0.01343) (0.4200,0.01254) (0.4300,0.01172) (0.4400,0.01096) (0.4500,0.01026) (0.4600,0.00961) (0.4700,0.00900) (0.4800,0.00844) (0.4900,0.00793) (0.5000,0.00744)};
\end{axis}
\end{tikzpicture}
\caption{Transmission and reflection probabilities for the modified hyperbolic P\"oschl--Teller potential, Eq.~\eqref{eq:PTmod}, with $\eta=2$ and $\nu=5/2$ (a well of depth $15\eta^2/4$ in the units $\hbar^2/2m=1$), the case of Fig.~7 of Ref.~\cite{ABA2009}. The abscissa is $E/\eta^2=k^2/2\eta^2$, the energy in the units $\hbar=m=1$ of that reference in units of $\eta^2$. Solid curves: $J$-matrix results from Eqs.~\eqref{eq:tan} and \eqref{eq:TRprob} with $N=120$, $\lambda=1.6\,\eta$ and quadrature on $[0,9]$, on a grid in steps of $0.005$ in $E/\eta^2$ (every second point is plotted, starting from $E/\eta^2=0.005$; the exact curves start from their limits $|T|^2=0$, $|R|^2=1$ at $E=0$); the blue curve is $|T|^2$, which rises from zero, and the red curve is $|R|^2=1-|T|^2$, which falls from one. Dashed curves: the exact result, Eq.~\eqref{eq:PTmodexact}. The two sets of curves coincide to within the width of the lines; the largest deviation of $|T|^2$ is $5.5\times10^{-5}$ (Table~\ref{tab:PTmod}).}
\label{fig:PTmod}
\end{figure}
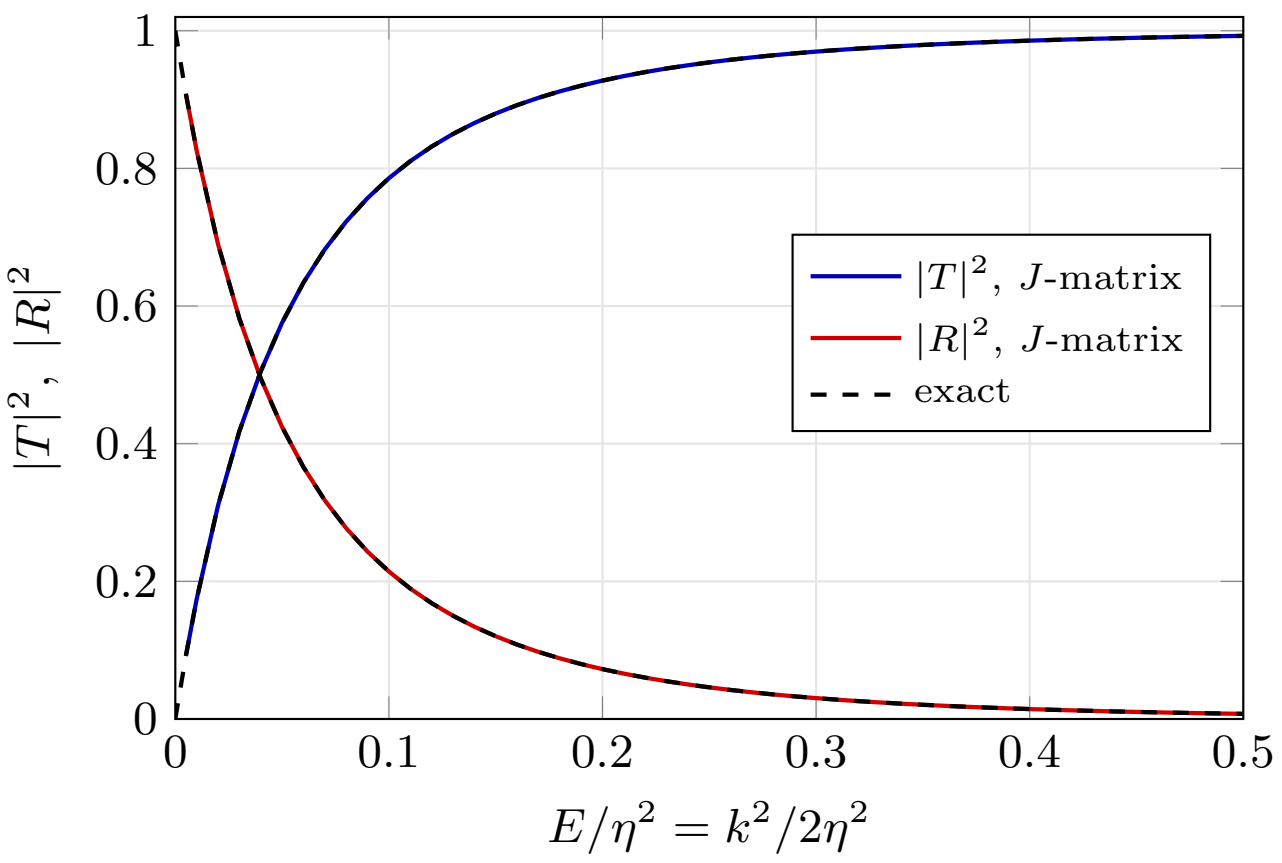

Figure~\ref{fig:PTmod} shows $|T|^2$ and $|R|^2$ for $\nu=5/2$, the case of Fig.~7 of Ref.~\cite{ABA2009}, as functions of $E/\eta^2=k^2/2\eta^2$, that is, of the energy in the units $\hbar=m=1$ of that reference. The $J$-matrix curves cannot be distinguished from the exact ones on the scale of the figure; the largest deviation of $|T|^2$ on the grid of the figure is $5.5\times10^{-5}$. Table~\ref{tab:PTmod} gives representative values, Table~\ref{tab:PTnu} compares four values of $\nu$ and Table~\ref{tab:PTconv} shows the dependence on $N$ and $\lambda$. The exact transmission is the same for $\nu=1/2$, $3/2$ and $5/2$, because $\sin^2\nu\pi=1$ for all three, although the potentials differ in sign and strength (a barrier of height $\eta^2/4$ and wells of depth $3\eta^2/4$ and $15\eta^2/4$); the $J$-matrix values reproduce this equality to within the errors of Table~\ref{tab:PTnu}. For integer $\nu$ the potential is reflectionless, $|R|^2=0$, and for $\nu=2$ the $J$-matrix scheme gives $|R|^2\le3.3\times10^{-7}$ over the grid.

\begin{table*}[t]
\caption{Modified P\"oschl--Teller potential, Eq.~\eqref{eq:PTmod}, with $\eta=2$ and $\nu=5/2$: exact and $J$-matrix transmission and reflection probabilities at five wavenumbers $k$, for $N=120$ and $\lambda=1.6\,\eta$. The second column is $E/\eta^2=k^2/2\eta^2$, the abscissa of Fig.~\ref{fig:PTmod}. The exact values are from Eq.~\eqref{eq:PTmodexact}, the $J$-matrix values from Eqs.~\eqref{eq:tan} and \eqref{eq:TRprob}, and the last column is the absolute difference of the transmission probabilities. The $J$-matrix values satisfy $|T|^2+|R|^2=1$ to rounding error by construction.}
\label{tab:PTmod}
\footnotesize\setlength{\tabcolsep}{3pt}
\begin{ruledtabular}
\begin{tabular}{llccccc}
$k$ & $E/\eta^2$ & $|T|^2_{\rm exact}$ & $|T|^2_J$ & $|R|^2_{\rm exact}$ & $|R|^2_J$ & $\big||T|^2_J-|T|^2_{\rm exact}\big|$\\
\hline
0.25 & 0.0078 & 0.13964 & 0.13960 & 0.86036 & 0.86040 & $4.1\times10^{-5}$\\
0.50 & 0.0312 & 0.43007 & 0.43008 & 0.56993 & 0.56992 & $1.3\times10^{-5}$\\
1.00 & 0.1250 & 0.84117 & 0.84117 & 0.15883 & 0.15883 & $3.8\times10^{-6}$\\
1.50 & 0.2812 & 0.96470 & 0.96469 & 0.03530 & 0.03531 & $1.2\times10^{-5}$\\
2.00 & 0.5000 & 0.99256 & 0.99255 & 0.00744 & 0.00745 & $1.0\times10^{-5}$\\
\end{tabular}
\end{ruledtabular}
\end{table*}

\begin{table*}[t]
\caption{The modified P\"oschl--Teller potential, Eq.~\eqref{eq:PTmod}, for four values of $\nu$ and $\eta=2$, $N=120$, $\lambda=1.6\,\eta$. The third column gives the central value $V(0)/\eta^2=-\nu(\nu-1)$ and the next its character; $\sin^2\nu\pi$ is the quantity that fixes the exact transmission in Eq.~\eqref{eq:PTmodexact}. The last column is the largest absolute difference between the $J$-matrix and the exact $|T|^2$ on the grid $E/\eta^2=0.005,0.010,\dots,0.5$ ($100$ values of $k$). For $\nu=1/2$, $3/2$ and $5/2$ the exact $|T|^2$ is the same function of $k$ although the potentials differ in sign and strength; for $\nu=2$ the potential is reflectionless and the exact $|T|^2$ is $1$.}
\label{tab:PTnu}
\footnotesize\setlength{\tabcolsep}{3pt}
\begin{ruledtabular}
\begin{tabular}{llcccc}
$\nu$ & $V(0)/\eta^2$ & character & $\sin^2\nu\pi$ & $\max_k\big||T|^2_J-|T|^2_{\rm exact}\big|$\\
\hline
1/2 & $+1/4$ & barrier & 1 & $3.3\times10^{-6}$\\
3/2 & $-3/4$ & well & 1 & $9.4\times10^{-5}$\\
2 & $-2$ & well (reflectionless) & 0 & $3.2\times10^{-7}$\\
5/2 & $-15/4$ & well & 1 & $5.5\times10^{-5}$\\
\end{tabular}
\end{ruledtabular}
\end{table*}

\begin{table}[t]
\caption{Convergence of the $J$-matrix transmission probability for the modified P\"oschl--Teller potential with $\nu=5/2$ and $\eta=2$: the largest absolute difference from the exact Eq.~\eqref{eq:PTmodexact} over the grid $E/\eta^2=0.01,0.02,\dots,0.5$ ($50$ values of $k$), for four block sizes $N$ and three values of the scale ratio $\lambda/\eta$. The error decreases with $N$ for all three ratios and is smallest for $\lambda/\eta=1.6$ at every $N$ shown, which is the ratio used in the rest of this subsection; at $\lambda/\eta=0.8$ and $3.2$ a larger $N$ is needed for the same accuracy. The corresponding scan for the Gaussian is Table~\ref{tab:conv}.}
\label{tab:PTconv}
\footnotesize\setlength{\tabcolsep}{3pt}
\begin{ruledtabular}
\begin{tabular}{lcccc}
$\lambda/\eta$ & $N=40$ & $N=80$ & $N=120$ & $N=160$\\
\hline
0.8 & $2.2\times10^{-3}$ & $3.4\times10^{-4}$ & $1.7\times10^{-4}$ & $1.0\times10^{-4}$\\
1.6 & $2.7\times10^{-4}$ & $8.9\times10^{-5}$ & $5.1\times10^{-5}$ & $3.0\times10^{-5}$\\
3.2 & $1.3\times10^{-3}$ & $4.7\times10^{-4}$ & $2.5\times10^{-4}$ & $1.5\times10^{-4}$\\
\end{tabular}
\end{ruledtabular}
\end{table}

\subsection{Off-centre potential: coupled channels}\label{sec:shift}
By Eq.~\eqref{eq:shift}, moving the potential to $x_0$ leaves $|T|^2$ and $|R|^2$ unchanged and multiplies $R$ by $\ee^{2\ii kx_0}$, so that for $x_0=\pi/2$ one has $\arg R=\arg R_0+\pi k$ (mod $2\pi$). In a basis centred at the origin the shifted Gaussian $V_\sigma(x-x_0)$ has no definite parity: its odd part $V_{\rm o}$ does not vanish, the block $V^{+-}$ of Eq.~\eqref{eq:Vblocks} is non-zero, and the two channels are coupled. This is the case that needs all four reference solutions of Table~\ref{tab:ref} and the full system \eqref{eq:Wsys}, and the shift law is therefore a stringent test of the coupled formulation, in particular of the relative phase of the two channels fixed by Eq.~\eqref{eq:abgh}. We take $g=2$, $\sigma=0.2$ and $x_0=\pi/2$, with $\lambda\sigma=1.6$ and quadrature on $[0,x_0+12\sigma]$.

Table~\ref{tab:shift} lists, for $N=200$, the transmission and reflection probabilities obtained for $x_0=\pi/2$ together with the direct integration of the Schr\"odinger equation and with the $J$-matrix value for $x_0=0$, and the deviation of the phase of $R$ from the shift law. Table~\ref{tab:shiftconv} shows the dependence on $N$. The $J$-matrix values for $x_0=\pi/2$ agree with the reference integration to $4.8\times10^{-5}$ in $|T|^2$ and to $7.4\times10^{-5}$ in $R$, and they agree with the $J$-matrix values for $x_0=0$ to $5.2\times10^{-5}$. The phase of $R$ obeys the shift law to $1.2\times10^{-4}$ rad. Unitarity, $|T|^2+|R|^2=1$, is not built into the coupled system, and it holds to $3.2\times10^{-14}$. If the coupling is neglected, that is, if $V^{+-}$ is set to zero, the error in $|T|^2$ is $0.28$ at every $N$ (last column of Table~\ref{tab:shiftconv}), so that the odd part of the potential cannot be dropped, and the second sine-like and cosine-like pair is indispensable. At the same $N$ the errors for the off-centre potential are about an order of magnitude larger than for the centred one (first two columns of Table~\ref{tab:shiftconv}).

\begin{table*}[t]
\caption{Off-centre Gaussian $V_\sigma(x-x_0)$ with $g=2$, $\sigma=0.2$ and $x_0=\pi/2$, for which the two channels are coupled. The $J$-matrix results are for $N=200$ and $\lambda\sigma=1.6$ with the basis centred at the origin; the reference results are from direct integration of the Schr\"odinger equation. Columns: wavenumber $k$; $|T|^2$ for the centred potential ($x_0=0$, $J$-matrix); $|T|^2$ for $x_0=\pi/2$ from the $J$-matrix method and from direct integration; $|R|^2$ for $x_0=\pi/2$ from the same two methods; and $\Delta\varphi=\arg R(x_0=\pi/2)-\arg R(x_0=0)-\pi k$ (mod $2\pi$) from the $J$-matrix method, which vanishes if the shift law $R=R_0\,\ee^{2\ii kx_0}$ holds. The transmission probability does not depend on $x_0$, as required, and $\Delta\varphi$ is of order $10^{-4}$ rad.}
\label{tab:shift}
\footnotesize\setlength{\tabcolsep}{2.5pt}
\begin{ruledtabular}
\begin{tabular}{lcccccc}
$k$ & $|T|^2$, $x_0{=}0$ & $|T|^2_J$ & $|T|^2_{\rm ref}$ & $|R|^2_J$ & $|R|^2_{\rm ref}$ & $\Delta\varphi$\\
\hline
0.5 & 0.14381 & 0.14379 & 0.14381 & 0.85621 & 0.85619 & $-0.6\times10^{-4}$\\
1.0 & 0.42999 & 0.43004 & 0.42999 & 0.56996 & 0.57001 & $-0.3\times10^{-4}$\\
1.5 & 0.67304 & 0.67302 & 0.67304 & 0.32698 & 0.32696 & $-1.2\times10^{-4}$\\
2.0 & 0.82737 & 0.82736 & 0.82737 & 0.17264 & 0.17263 & $-0.6\times10^{-4}$\\
3.0 & 0.95877 & 0.95877 & 0.95877 & 0.04123 & 0.04123 & $+0.2\times10^{-4}$\\
\end{tabular}
\end{ruledtabular}
\end{table*}

\begin{table*}[t]
\caption{Convergence of the coupled-channel $J$-matrix calculation for the off-centre Gaussian of Table~\ref{tab:shift} ($g=2$, $\sigma=0.2$, $x_0=\pi/2$, $\lambda\sigma=1.6$) with the block size $N$, each entry being the largest deviation over the five wavenumbers $k=0.5,1,1.5,2,3$. Columns: the error of $|T|^2$ for the centred potential, for comparison; the error of $|T|^2$ and of the complex amplitude $R$ for $x_0=\pi/2$, relative to direct integration; the error of the shift law for $\arg R$; and the error of $|T|^2$ when the coupling block $V^{+-}$ is dropped, which does not decrease with $N$ because the neglected odd part of the potential does not become smaller.}
\label{tab:shiftconv}
\footnotesize\setlength{\tabcolsep}{2.5pt}
\begin{ruledtabular}
\begin{tabular}{lccccc}
$N$ & $x_0{=}0$ & $x_0{=}\pi/2$, $|T|^2$ & $x_0{=}\pi/2$, $R$ & $\Delta\varphi$ & $V^{+-}$ dropped\\
\hline
80 & $8.8\times10^{-6}$ & $1.8\times10^{-4}$ & $1.3\times10^{-3}$ & $1.2\times10^{-3}$ & 0.28\\
120 & $6.6\times10^{-6}$ & $1.2\times10^{-4}$ & $2.9\times10^{-4}$ & $3.9\times10^{-4}$ & 0.28\\
160 & $3.9\times10^{-6}$ & $6.8\times10^{-5}$ & $1.7\times10^{-4}$ & $2.4\times10^{-4}$ & 0.28\\
200 & $3.4\times10^{-6}$ & $4.8\times10^{-5}$ & $7.4\times10^{-5}$ & $1.2\times10^{-4}$ & 0.28\\
\end{tabular}
\end{ruledtabular}
\end{table*}

\section{Discussion}\label{sec:disc}

The $J$-matrix treatment has several attractive features here. For an even potential parity decouples the two channels, and in general the channels are coupled only through the odd part of the potential, Eq.~\eqref{eq:Vblocks}. The four reference solutions are elementary, and the potential enters only through the boundary Green's function, $G^\pm_N$ of Eq.~\eqref{eq:tan} or, with coupling, the $2\times2$ matrix $\mathcal G$ of Eq.~\eqref{eq:Gbd}. The method is not spectral in this setting, however: the Gaussian is only approximately represented by the first $N$ basis functions, and the accuracy we reach ($10^{-5}$--$10^{-4}$ in $\tan\delta$ at
$N\sim80$) is governed by the basis scale and by the quadrature. For narrow potentials the scale has to grow like $1/\sigma$, which is why $\lambda\sigma$ was kept fixed.

The analytic results also say something about the delta limit itself. The approach is linear in the width, with a coefficient given by the mean separation $\Lambda_\rho$ of Eq.~\eqref{eq:Lambda}; the sifting integral
$\int V_\epsilon f\,\dd x$ alone would have suggested a quadratic approach. The odd channel is touched only at $O(\epsilon^2)$, so the leading finite-width effect sits entirely in the even channel. The comparison with the exact
P\"oschl--Teller result (Sec.~\ref{sec:PT}) shows that, at this order, the profile enters only through $\Lambda_\rho$. The assumption on $\rho$ matters. For a Lorentzian, $m_2=\infty$ and $\Lambda_\rho=\infty$,
Proposition~\ref{prop:born} does not apply, and one expects a slower, non-analytic approach to the delta limit.

The Gaussian is close in shape to the P\"oschl--Teller profile (Fig.~\ref{fig:V}b), which raises the question of what the $J$-matrix method offers. For the $\sech^2$ profile itself it offers nothing: Eq.~\eqref{eq:TPT} is exact and simpler, whereas the $J$-matrix result is accurate only to about $10^{-5}$
(Table~\ref{tab:PTJM}). The advantage lies elsewhere. First, the closed-form solution belongs to one family of profiles and is lost as soon as the shape changes. The Gaussian has no elementary solution, and the $J$-matrix scheme needs only a new potential block $V_{nm}$ to reach the same accuracy
($10^{-5}$) for both profiles (Sec.~\ref{sec:numerics} and Table~\ref{tab:PTJM}). Second, the exact formula gives $|T|^2$, whereas the $J$-matrix scheme delivers the even and odd phase shifts separately, so that $T$ and $R$ with their phases follow from Eqs.~\eqref{eq:T} and \eqref{eq:R}. Third, the exactly solvable case alone cannot say whether the finite-width correction is a
property of the $\sech^2$ shape or something general. A second, independently computed profile is what allowed us to identify the mean separation $\Lambda_\rho$ as the controlling quantity (Sec.~\ref{sec:PT}). Finally, the accuracy is controlled by $N$ and $\lambda$, the same procedure applies to any localised potential, including potentials without definite parity (Sec.~\ref{sec:shift}), and the boundary
Green's function also governs bound-state and resonance poles, although we have not pursued that here.

The formulation above follows Eqs.~(3.25)--(3.28) of Ref.~\cite{ABA2009}; only the basis differs. The reduction to the half line, the way in which the left-incident amplitudes $T$ and $R$ are recovered from the two channels, and the choice of the Laguerre bases are explained in Appendix~\ref{app:C}; nothing in this paper depends on the choice of basis.

Within the TRA one would look instead for a basis in which the full operator $H-E$ is tridiagonal for a member of the narrow-profile family \cite{AlhaidariBahlouli2008,Alhaidari2017,AlhaidariBahlouli2019}. That would give exact spectra
and phase shifts, but we have not found such a basis for the Gaussian, which is why the truncated $J$-matrix scheme is used here.

Some limitations should be kept in mind. The identification of the tail coefficients with free waves, Eq.~\eqref{eq:tails} and Proposition~\ref{prop:phase}, relies on the general $J$-matrix theory \cite{HellerYamani1974a,YF1975,Jbook2008} and was checked numerically
rather than reproved. The $J$-matrix calculations were done for the repulsive Gaussian (centred and off-centre), for the $\sech^2$ profile (Table~\ref{tab:PTJM}) and for the modified P\"oschl--Teller potential (Sec.~\ref{sec:PTmod}); the comparison of Sec.~\ref{sec:PT} otherwise sets the exact $\sech^2$ solution against the Gaussian $J$-matrix values. The bound states of the attractive Gaussian were
obtained by finite differences and perturbation theory, not within the $J$-matrix scheme, where they appear as poles of the $S$-matrix at imaginary $k$. The proof of Eq.~\eqref{eq:E0} is a perturbative sketch supported by
Table~\ref{tab:bound}.

\section{Conclusion}\label{sec:concl}

We have applied the one-dimensional $J$-matrix method, whose reference problem has two sine-like and two cosine-like solutions because $H_0$ is even, to the Gaussian-regularised delta potential in Laguerre bases. The scattering amplitudes follow from a $2\times2$ linear system for $W_\pm=T\pm R$, which for even potentials decouples into closed-form phase shifts through the boundary Green's function of the potential
block. The resulting transmission probabilities agree with direct integration to a few parts in $10^{5}$, and the same scheme reproduces the exact transmission of the modified P\"oschl--Teller potential of Ref.~\cite{ABA2009} and, with the channels coupled, that of an off-centre Gaussian, both to a few parts in $10^{5}$. For a general even profile with finite fourth moment, the point-interaction limit is approached linearly in the width, with
$\tan\delta_e=-(g/2k)[1+(g\Lambda_\rho/2)\epsilon]+O(\epsilon^2)$, $\tan\delta_o=O(\epsilon^2)$ and a relative bound-state shift $-g\Lambda_\rho\epsilon$. The Gaussian has $\Lambda=2/\sqrt\pi$ and the $\sech^2$ profile has
$\Lambda=1$, consistent with the exact P\"oschl--Teller solution. Applied to the $\sech^2$ profile itself, the same scheme reproduces the exact transmission to $3.1\times10^{-5}$, which supports its use for profiles without a closed-form solution. Natural next steps are a $J$-matrix treatment of the bound-state poles, heavy-tailed profiles such as the Lorentzian, and delta potentials inside confining geometries.

\begin{acknowledgments}
Tunde Joseph Osunmusanmi appreciates the support of the Saudi Center for Theoretical Physics during the preparation of this project. This research was funded by Khalifa University of Science and Technology through Project ID KU-INT-RIG-2024-8474000739. We thank A. D. Alhaidari for comments on the first version of this paper, which led us to formulate the method with two sine-like and two cosine-like reference solutions.
\end{acknowledgments}

\appendix

\section{Proofs of the lemmas}\label{app:A}

\begin{proof}[Proof of Lemma~\ref{lem:tri}]
Take $\lambda=1$; the dependence on $\lambda$ follows from $x\to\lambda x$ ($T\propto\lambda$, $S\propto\lambda^{-1}$).
Let $w_n=y\,\ee^{-y/2}L_n^{(1)}(y)$, so that $\chi_n=w_n/(n+1)$. Orthogonality,
$\int_0^\infty y\,\ee^{-y}L_n^{(1)}L_m^{(1)}\dd y=(n+1)\,\delta_{nm}$, and the recurrence
$yL_n^{(1)}=(2n+2)L_n^{(1)}-(n+1)L_{n+1}^{(1)}-(n+1)L_{n-1}^{(1)}$ \cite{Szego1975,DLMF} give
\begin{align}
  \int_0^\infty w_nw_m\,\dd y&=\int_0^\infty y\,\ee^{-y}\,\nonumber\\
  &\quad\times[yL_n^{(1)}]\,L_m^{(1)}\dd y\nonumber\\
  &=2(n+1)^2\delta_{nm}-(n+1)(n+2)\,\delta_{m,n+1}\nonumber\\
  &\quad-n(n+1)\,\delta_{m,n-1},
\end{align}
and division by $(n+1)(m+1)$ yields $S^{(1)}$ in \eqref{eq:oddmat}. For $T$, the Laguerre equation
$yL''+(2-y)L'+nL=0$ gives $(yL)''=yL'-nL$, hence
\begin{align}
  w_n''&=\ee^{-y/2}\Big[(yL_n^{(1)})''-(yL_n^{(1)})'+\tfrac14\,yL_n^{(1)}\Big]\nonumber\\
  &=\ee^{-y/2}\Big[-(n+1)L_n^{(1)}+\tfrac14\,yL_n^{(1)}\Big],
\end{align}
that is, $-w_n''=(n+1)\,\ee^{-y/2}L_n^{(1)}-\tfrac14w_n$. Since $w_n(0)=0$,
\begin{align}
  \int_0^\infty w_n'w_m'\,\dd y&=\int_0^\infty w_n\,(-w_m'')\,\dd y\nonumber\\
  &=(n+1)^2\delta_{nm}-\tfrac14\int_0^\infty w_nw_m\,\dd y,
\end{align}
and division by $(n+1)(m+1)$ gives $T^{(1)}=I-\tfrac14S^{(1)}$, i.e.\ the entries in \eqref{eq:oddmat}.

For the even basis, $\phi_n=\chi_{n-1}$ for $n\ge1$ gives the same entries in that block. Moreover
$\int_0^\infty\phi_0\chi_m\,\dd y=\int_0^\infty y\,\ee^{-y}L_m^{(1)}\dd y/(m+1)=\delta_{m0}$, so $S^{(1)}_{00}=S^{(1)}_{01}=1$
and $S^{(1)}_{0m}=0$ for $m\ge2$. Since $\phi_0'=-\tfrac12\phi_0$, $\phi_0''=\tfrac14\phi_0$ and $\phi_m(0)=0$ for $m\ge1$,
integration by parts gives $T^{(1)}_{0m}=-\tfrac14S^{(1)}_{0m}$ for $m\ge1$, while
$T^{(1)}_{00}=\int_0^\infty\tfrac14\ee^{-y}\dd y=\tfrac14=\tfrac14S^{(1)}_{00}$.
\end{proof}

\begin{proof}[Proof of Lemma~\ref{lem:proj}]
The generating function $\sum_nL_n^{(1)}(x)z^n=(1-z)^{-2}\exp[-xz/(1-z)]$ \cite{Szego1975,DLMF} gives
\begin{align}
  \sum_nz^n\!\int_0^\infty\!\!x\,\ee^{-sx}L_n^{(1)}\dd x&=\frac{1}{(1-z)^2[\,s+z/(1-z)\,]^2}\nonumber\\
  &=\frac1{s^2}\Big[1-\frac{s-1}{s}\,z\Big]^{-2},
\end{align}
so that $\int_0^\infty x\,\ee^{-sx}L_n^{(1)}\dd x=(n+1)(s-1)^n/s^{n+2}$ for $\mathrm{Re}\,s>0$. For $\lambda=1$ take
$s=\tfrac12-\ii k=\rho_s\,\ee^{-\ii\varphi}$ with $\rho_s^2=k^2+\tfrac14$ and $\varphi=\arctan2k$; then $s-1=-\bar s=-\rho_s\,\ee^{\ii\varphi}$ and
\begin{equation}
  \int_0^\infty\chi_n\,\ee^{\ii kx}\dd x=\frac{(s-1)^n}{s^{n+2}}=\frac{(-1)^n\ee^{\ii(2n+2)\varphi}}{\rho_s^2}.
\end{equation}
With $\theta=\pi-2\varphi$ one has $\tan(\theta/2)=\cot\varphi=1/2k$ and $\ee^{\ii(2n+2)\varphi}=(-1)^{n+1}\ee^{-\ii(n+1)\theta}$, which
gives the first formula for $\lambda=1$. For general $\lambda$, $\chi_n(x)=\chi_n^{(\lambda=1)}(\lambda x)$, so the integral equals
$\lambda^{-1}$ times the $\lambda=1$ result at wavenumber $k/\lambda$, which is the stated expression. The second formula is elementary.
\end{proof}

\begin{proof}[Proof of Lemma~\ref{lem:free}]
Taking real and imaginary parts of Lemma~\ref{lem:proj} and using
$2-2\cos\theta=\lambda^2/(k^2+\lambda^2/4)$ (from $\tan(\theta/2)=\lambda/2k$), the odd-channel projections are
\begin{align}
  \int\chi_n\sin kx\,\dd x&=\frac{2-2\cos\theta}{\lambda}\sin((n+1)\theta),\nonumber\\
  \int\chi_n\cos kx\,\dd x&=-\frac{2-2\cos\theta}{\lambda}\cos((n+1)\theta).
\end{align}
Since $S=S^{(1)}/\lambda$ and $(S^{(1)}c)_n=2c_n-c_{n-1}-c_{n+1}$ (with $c_{-1}=0$), $c_n=\sin((n+1)\theta)$ gives
$(S^{(1)}c)_n=(2-2\cos\theta)c_n$ for all $n\ge0$, proving the first claim in (a). For $c_n=-\cos((n+1)\theta)$ the rows $n\ge1$ are
the same identity, whereas in row $0$,
$(S^{(1)}c)_0=-2\cos\theta+\cos2\theta=(2-2\cos\theta)c_0-1$. Hence $(Sc)_0=\int\chi_0\cos kx\,\dd x-1/\lambda$,
which is the stated defect.

In the even channel, for $n\ge1$ the projections are those above with $n+1\to n$; additionally
$\int\phi_0\cos kx\,\dd x=\tfrac12(2-2\cos\theta)/\lambda$ and $\int\phi_0\sin kx\,\dd x=k(2-2\cos\theta)/\lambda^2$. The rows of $S^{(1)}$ are
\begin{align}
  (S^{(1)}c)_0&=c_0+c_1,\qquad (S^{(1)}c)_1=c_0+2c_1-c_2,\nonumber\\
  (S^{(1)}c)_n&=2c_n-c_{n-1}-c_{n+1}\quad(n\ge2).
\end{align}
For $c_n=\sin n\theta$ ($c_0=0$): rows $n\ge2$ and row $1$ give $(2-2\cos\theta)\sin n\theta$, as required, and row $0$ requires
$\sin\theta=(2-2\cos\theta)\,k/\lambda$, i.e.\ $\cos(\theta/2)=(2k/\lambda)\sin(\theta/2)$, which is $\tan(\theta/2)=\lambda/2k$.
For $c_0=1$, $c_n=-\cos n\theta$ ($n\ge1$): rows $n\ge2$ are the bulk identity; row $1$ gives
$1-2\cos\theta+\cos2\theta=-(2-2\cos\theta)\cos\theta$ (since $\cos2\theta=2\cos^2\theta-1$); and row $0$ gives $1-\cos\theta=\tfrac12(2-2\cos\theta)$,
equal to $\lambda\int\phi_0\cos kx\,\dd x$. This proves (b).
\end{proof}

\section{Proofs of the small-width results}\label{app:B}

\begin{proof}[Proof of Eqs.~\eqref{eq:Lambda} and \eqref{eq:Lambdavalues}]
For real $u,v$, $|u-v|=\int[\mathbf 1(u\le t<v)+\mathbf 1(v\le t<u)]\,\dd t$. Taking the expectation for independent $u,v\sim\rho$ gives
$\Lambda_\rho=2\int F(1-F)\,\dd t$. For the Gaussian, $u-v\sim N(0,2)$ and $\langle|u-v|\rangle=\sqrt2\cdot\sqrt{2/\pi}=2/\sqrt\pi$. For
$\rho=\tfrac12\sech^2$, $F=(1+\tanh t)/2$, $F(1-F)=\tfrac14\sech^2t$ and $\Lambda=2\cdot\tfrac14\int\sech^2t\,\dd t=1$.
\end{proof}

\begin{proof}[Proof of Proposition~\ref{prop:born}]
Write $V=g\rho_\epsilon$ with $\rho_\epsilon(x)=\epsilon^{-1}\rho(x/\epsilon)$ and set $u=\sqrt{V}\,\psi$. Then
Eq.~\eqref{eq:LS} becomes
\begin{align}
  u&=u_0+\mathcal K u,\quad u_0=\sqrt V\,\psi^{(0)},\nonumber\\
  \mathcal K(x,y)&=\sqrt{V(x)}\,\frac{\sin(k|x-y|)}{2k}\,\sqrt{V(y)}.
\end{align}
Since $|\sin(kr)|/2k\le r/2$, the Hilbert--Schmidt norm obeys \cite{ReedSimon3}
\begin{equation}
  \begin{aligned}
  \|\mathcal K\|_{\rm HS}^2&\le\frac14\iint V(x)V(y)(x-y)^2\,\dd x\,\dd y\\
  &=\frac{g^2\epsilon^2m_2}{2}\equiv q^2,
  \end{aligned}
\end{equation}
so the Neumann series $u=\sum_{j\ge0}\mathcal K^ju_0$ converges for $q<1$, i.e.\ for $\epsilon$ small enough at fixed $g$. Equation~\eqref{eq:tanint} becomes
$\tan\delta=-(2k)^{-1}\sum_j\langle u_0|\mathcal K^j|u_0\rangle$ (with $u_0$ built from $\cos$ or $\sin$ according to parity), and
$|\langle u_0|\mathcal K^j|u_0\rangle|\le\|u_0\|^2q^j$. Let $\hat\rho(s)=\int\rho(u)\cos(su)\,\dd u$, so that $0\le1-\hat\rho(s)\le m_2s^2/2$.

\emph{Even channel.} Here $\|u_0\|^2=\int V\cos^2ky\,\dd y=\tfrac g2[1+\hat\rho(2k\epsilon)]\le g$, so the terms $j\ge2$ are $O(\epsilon^2)$,
and the $j=0$ term equals $g+O(\epsilon^2)$. For $j=1$, use $\sin(kr)/2k=r/2+R$ with $|R|\le k^2r^3/12$ and $\cos kx\cos ky=1+O(k^2(x^2+y^2))$ on the
support; the finite fourth moment of $\rho$ bounds the resulting integrals, giving
\begin{align}
  \langle u_0|\mathcal K|u_0\rangle&=\frac12\iint V(x)V(y)\,|x-y|\,\dd x\,\dd y+O(\epsilon^3)\nonumber\\
  &=\frac{g^2\Lambda_\rho}{2}\,\epsilon+O(\epsilon^3).
\end{align}
Adding the terms, $\int\cos(ky)V\psi_e\,\dd y=g+\tfrac12g^2\Lambda_\rho\epsilon+O(\epsilon^2)$, and \eqref{eq:borne} follows from \eqref{eq:tanint}.

\emph{Odd channel.} Now $\|u_0\|^2=\int V\sin^2ky\,\dd y=\tfrac g2[1-\hat\rho(2k\epsilon)]=gk^2m_2\epsilon^2+O(\epsilon^4)$, so the terms $j\ge2$ are
$O(\epsilon^4)$ and the $j=1$ term is bounded by $\tfrac12\iint VV\,|\sin kx\sin ky|\,|x-y|=O(g^2k^2\epsilon^3)$. The $j=0$ term gives \eqref{eq:borno}.

Finally, $|T|^2=\cos^2(\delta_e-\delta_o)$ with $\delta_o=O(\epsilon^2)$, so $|T|^2=1/(1+\tan^2\delta_e)+O(\epsilon^2)$. From \eqref{eq:borne},
$\tan^2\delta_e=(g^2/4k^2)(1+g\Lambda_\rho\epsilon)+O(\epsilon^2)$. Expanding about $\tan^2\delta_e=g^2/4k^2$ and using
$(g^2/4k^2)\,|T_\delta|^2=1-|T_\delta|^2$ gives \eqref{eq:Tsig}.
\end{proof}

\begin{proof}[Derivation of Eq.~\eqref{eq:E0} (sketch)]
For $V=-g\rho_\epsilon$ and $E=-\kappa^2$ the even bound-state equation is $\psi=(g/2\kappa)\int\ee^{-\kappa|x-y|}\rho_\epsilon(y)\psi(y)\,\dd y$.
With $u=\sqrt{\rho_\epsilon}\,\psi$ this reads $u=\mathcal K_\kappa u$ with
$\mathcal K_\kappa(x,y)=(g/2\kappa)\sqrt{\rho_\epsilon(x)}\,\ee^{-\kappa|x-y|}\sqrt{\rho_\epsilon(y)}$,
so a bound state exists when $\mathcal K_\kappa$ has eigenvalue $1$. Writing $\ee^{-\kappa r}=1-\kappa r+O(\kappa^2r^2)$, $\mathcal K_\kappa$ is the rank-one operator
$(g/2\kappa)\,|\sqrt{\rho_\epsilon}\rangle\langle\sqrt{\rho_\epsilon}|$ (eigenvalue $g/2\kappa$, since $\|\sqrt{\rho_\epsilon}\|=1$) plus a perturbation of relative size
$O(\kappa\epsilon)$. To first order in this perturbation the leading eigenvalue is
$(g/2\kappa)[1-\kappa\epsilon\Lambda_\rho+O(\kappa^2\epsilon^2)]$, and the second-order correction is $O(\epsilon^2)$. Setting it equal to $1$ gives
$\kappa=(g/2)[1-\kappa\epsilon\Lambda_\rho]+O(\epsilon^2)$, i.e.\ $\kappa=(g/2)[1-(g\Lambda_\rho/2)\epsilon]+O(\epsilon^2)$ and Eq.~\eqref{eq:E0}. For the
$\sech^2$ profile this reproduces the exact P\"oschl--Teller expansion \cite{PT1933,LL1977}, and the Gaussian case is checked numerically in Table~\ref{tab:bound}.
\end{proof}

\section{Left-incident scattering, the half-line reduction and the choice of basis}\label{app:C}

\subsection{Scattering from the left and the two channels}
The physical problem has a wave incident from the left, a reflected wave to the left and a transmitted wave to the right,
\begin{align}
  \psi(x)&\to\ee^{\ii kx}+R\,\ee^{-\ii kx}\quad(x\to-\infty),\nonumber\\
  \psi(x)&\to T\,\ee^{\ii kx}\quad(x\to+\infty).
  \label{eq:Cleft}
\end{align}
For an even potential $\psi(-x)$ is also a solution, so that $\psi_{\rm e}(x)=\tfrac12[\psi(x)+\psi(-x)]$ and $\psi_{\rm o}(x)=\tfrac12[\psi(x)-\psi(-x)]$ are solutions with definite parity. For $x\to+\infty$ the argument $-x$ tends to $-\infty$, where $\psi(-x)\to\ee^{-\ii kx}+R\,\ee^{\ii kx}$. Hence
\begin{align}
  \psi_{\rm e}(x)&\to\tfrac12\big[\ee^{-\ii kx}+(T+R)\,\ee^{\ii kx}\big],\\
  \psi_{\rm o}(x)&\to-\tfrac12\big[\ee^{-\ii kx}-(T-R)\,\ee^{\ii kx}\big].
\end{align}
On the other hand, the even solution with phase shift $\delta_{\rm e}$ is $\cos(kx+\delta_{\rm e})\propto\ee^{-\ii kx}+\ee^{2\ii\delta_{\rm e}}\ee^{\ii kx}$, and the odd solution with phase shift $\delta_{\rm o}$ is $\sin(kx+\delta_{\rm o})\propto\ee^{2\ii\delta_{\rm o}}\ee^{\ii kx}-\ee^{-\ii kx}$ for $x>0$. Comparing the coefficients of $\ee^{\ii kx}$ relative to $\ee^{-\ii kx}$ gives $T+R=\ee^{2\ii\delta_{\rm e}}=W_+$ and $T-R=\ee^{2\ii\delta_{\rm o}}=W_-$, that is,
\begin{equation}
  T=\tfrac12(W_++W_-),\qquad R=\tfrac12(W_+-W_-),
\end{equation}
which are Eqs.~\eqref{eq:T}, \eqref{eq:R} and \eqref{eq:TRW}. The wave that is incident from the left only is therefore the sum of an even and an odd standing wave, each of which has unit incoming amplitude on the half line $x>0$. The transmission to the right and the reflection to the left are read from the amplitudes $W_\pm$ of the outgoing waves $\ee^{\ii kx}$ in the two channels. For a potential without definite parity the two solutions $\psi_{\rm e}$ and $\psi_{\rm o}$ are coupled, and the same decomposition of Eq.~\eqref{eq:Cleft} gives the $2\times2$ system \eqref{eq:Wsys} for $W_\pm$ with $T$ and $R$ again given by Eq.~\eqref{eq:TRW}.

\subsection{Matrix elements on the half line}
For any integrable $F$ we have
\begin{equation}
  \int_{-\infty}^{\infty}F(x)\,\dd x=\int_0^\infty\big[F(x)+F(-x)\big]\dd x,
\end{equation}
which equals $2\int_0^\infty F\,\dd x$ only if $F$ is even. We use this for the basis \eqref{eq:xi}. Write $V=V_{\rm e}+V_{\rm o}$ with $V_{\rm e}(x)=\tfrac12[V(x)+V(-x)]$ and $V_{\rm o}(x)=\tfrac12[V(x)-V(-x)]$. The functions $\xi^+_n$ are even and the functions $\xi^-_n$ are odd, so that:
\begin{itemize}
\item $\xi^\pm_nV_{\rm e}\,\xi^\pm_m$ is even and $\xi^\pm_nV_{\rm o}\,\xi^\pm_m$ is odd. Then
\begin{align}
  \int_{-\infty}^\infty\xi^\pm_nV\,\xi^\pm_m\,\dd x
  &=2\int_0^\infty\frac{\phi^\pm_n}{\sqrt2}\,V_{\rm e}\,\frac{\phi^\pm_m}{\sqrt2}\,\dd x\nonumber\\
  &=\int_0^\infty\phi^\pm_nV_{\rm e}\,\phi^\pm_m\,\dd x=V^{\pm\pm}_{nm}.
\end{align}
\item $\xi^+_nV_{\rm e}\,\xi^-_m$ is odd and $\xi^+_nV_{\rm o}\,\xi^-_m$ is even. Then
\begin{align}
  \int_{-\infty}^\infty\xi^+_nV\,\xi^-_m\,\dd x
  &=2\int_0^\infty\frac{\phi^+_n}{\sqrt2}\,V_{\rm o}\,\frac{\phi^-_m}{\sqrt2}\,\dd x\nonumber\\
  &=\int_0^\infty\phi^+_nV_{\rm o}\,\phi^-_m\,\dd x=V^{+-}_{nm}.
\end{align}
\end{itemize}
This is Eq.~\eqref{eq:Vblocks}. The same holds for the matrix elements of $H_0$ and of the unit operator, for which the integrands are of the first kind, so that the full-line problem in the basis $\{\xi^\pm_n\}$ is the pair of half-line problems with the boundary conditions $\psi'(0)=0$ and $\psi(0)=0$.

\subsection{The choice of basis}
Any basis of the even and odd subspaces can be used in this reduction. We used the Laguerre functions $\phi^\pm_n(\lambda|x|)$ of Eqs.~\eqref{eq:oddbasis} and \eqref{eq:evenbasis} for three reasons. First, all four reference solutions, two sine-like and two cosine-like, are elementary trigonometric sequences (Table~\ref{tab:ref}). Second, $H_0$ and the overlap matrix are tridiagonal in each channel. Third, the functions decay exponentially, with the single scale $\lambda$ at our disposal. The Hermite functions of Ref.~\cite{ABA2009} fit the same reduction with $\phi^+_n=\sqrt2\,\psi_{2n}$ and $\phi^-_n=\sqrt2\,\psi_{2n+1}$, where $\psi_n$ are the normalised Hermite functions, and then $\xi^+_n=\psi_{2n}$ and $\xi^-_n=\psi_{2n+1}$. In that case the basis is orthonormal and Eqs.~\eqref{eq:xi} and \eqref{eq:Vblocks} hold unchanged, and only the reference solutions differ. Nothing in the formulation of this paper depends on the choice of basis.

\bibliography{references}

@book{Albeverio2005,
  author    = {Albeverio, Sergio and Gesztesy, Fritz and H{\o}egh-Krohn, Raphael and Holden, Helge},
  title     = {Solvable Models in Quantum Mechanics},
  edition   = {2nd},
  publisher = {AMS Chelsea Publishing},
  address   = {Providence, RI},
  year      = {2005}
}

@incollection{Jackiw1991,
  author    = {Jackiw, Roman},
  title     = {Delta function potentials in two- and one-dimensional quantum mechanics},
  booktitle = {M. A. B. B{\'e}g Memorial Volume},
  editor    = {Ali, A. and Hoodbhoy, P.},
  publisher = {World Scientific},
  address   = {Singapore},
  year      = {1991}
}

@article{PT1933,
  author  = {P{\"o}schl, G. and Teller, E.},
  title   = {Bemerkungen zur Quantenmechanik des anharmonischen Oszillators},
  journal = {Z. Phys.},
  volume  = {83},
  pages   = {143},
  year    = {1933}
}

@book{LL1977,
  author    = {Landau, L. D. and Lifshitz, E. M.},
  title     = {Quantum Mechanics: Non-Relativistic Theory},
  edition   = {3rd},
  publisher = {Pergamon},
  address   = {Oxford},
  year      = {1977}
}

@article{HellerYamani1974a,
  author  = {Heller, E. J. and Yamani, H. A.},
  title   = {New {$L^{2}$} approach to quantum scattering: Theory},
  journal = {Phys. Rev. A},
  volume  = {9},
  pages   = {1201--1208},
  year    = {1974},
  doi     = {10.1103/PhysRevA.9.1201}
}

@article{HellerYamani1974b,
  author  = {Heller, E. J. and Yamani, H. A.},
  title   = {{$J$}-matrix method: Application to {$S$}-wave electron-hydrogen scattering},
  journal = {Phys. Rev. A},
  volume  = {9},
  pages   = {1209--1214},
  year    = {1974},
  doi     = {10.1103/PhysRevA.9.1209}
}

@article{YF1975,
  author  = {Yamani, H. A. and Fishman, L.},
  title   = {{$J$}-matrix method: Extensions to arbitrary angular momentum and to {C}oulomb scattering},
  journal = {J. Math. Phys.},
  volume  = {16},
  pages   = {410},
  year    = {1975}
}

@book{Jbook2008,
  editor    = {Alhaidari, A. D. and Heller, E. J. and Yamani, H. A. and Abdelmonem, M. S.},
  title     = {The {$J$}-Matrix Method: Developments and Applications},
  publisher = {Springer},
  address   = {Dordrecht},
  year      = {2008}
}

@article{AlhaidariBahlouli2008,
  author  = {Alhaidari, A. D. and Bahlouli, H.},
  title   = {Extending the class of solvable potentials. {I}. The infinite potential well with a sinusoidal bottom},
  journal = {J. Math. Phys.},
  volume  = {49},
  pages   = {082102},
  year    = {2008},
  doi     = {10.1063/1.2963967}
}

@article{IsmailKoelink2011,
  author  = {Ismail, M. E. H. and Koelink, E.},
  title   = {The {$J$}-matrix method},
  journal = {Adv. Appl. Math.},
  volume  = {46},
  pages   = {379--395},
  year    = {2011},
  doi     = {10.1016/j.aam.2010.10.005}
}

@article{IsmailKoelink2012,
  author  = {Ismail, M. E. H. and Koelink, E.},
  title   = {Spectral properties of operators using tridiagonalization},
  journal = {Anal. Appl.},
  volume  = {10},
  pages   = {327--343},
  year    = {2012},
  doi     = {10.1142/S0219530512500157}
}

@article{Alhaidari2017,
  author  = {Alhaidari, A. D.},
  title   = {Solution of the nonrelativistic wave equation in the tridiagonal representation approach},
  journal = {J. Math. Phys.},
  volume  = {58},
  pages   = {072104},
  year    = {2017},
  doi     = {10.1063/1.4993197}
}

@article{AlhaidariBahlouli2019,
  author  = {Alhaidari, A. D. and Bahlouli, H.},
  title   = {Tridiagonal representation approach in quantum mechanics},
  journal = {Phys. Scr.},
  volume  = {94},
  pages   = {125206},
  year    = {2019},
  doi     = {10.1088/1402-4896/ab33cd}
}

@article{AlhaidariTaiwo2025JMatrix,
  author  = {Alhaidari, A. D. and Taiwo, T. J.},
  title   = {Nonlinear extension of the {$J$}-matrix method of scattering: a toy model},
  journal = {Arabian J. Math.},
  year    = {2025},
  doi     = {10.1007/s40065-025-00535-x}
}

@article{Taiwo2018,
  author  = {Taiwo, T. J.},
  title   = {Meixner--{P}ollaczek quantum system},
  journal = {Quantum Physics Letters},
  volume  = {1},
  pages   = {15--20},
  note    = {Article 070103},
  year    = {2018}
}

@article{Taiwo2019,
  author  = {Taiwo, T. J. and Oghre, E. O. and Njah, A. N.},
  title   = {Solution of {S}chr{\"o}dinger equation using tridiagonal representation approach in nonrelativistic quantum mechanics},
  journal = {Trans. Nigerian Assoc. Math. Phys.},
  volume  = {8},
  pages   = {31--52},
  year    = {2019}
}

@article{AlhaidariTaiwo2023,
  author  = {Alhaidari, A. D. and Taiwo, T. J.},
  title   = {Energy spectrum design and potential function engineering},
  journal = {Theor. Math. Phys.},
  volume  = {216},
  pages   = {1024--1035},
  year    = {2023}
}

@article{AlhaidariTaiwo2021,
  author  = {Alhaidari, A. D. and Taiwo, T. J.},
  title   = {Confined systems with a linear energy spectrum},
  journal = {Mod. Phys. Lett. A},
  volume  = {36},
  pages   = {2150064},
  year    = {2021}
}

@article{Taiwo2020,
  author  = {Taiwo, T. J.},
  title   = {Potential function of the {W}ilson--{R}acah quantum system},
  journal = {J. Math. Phys.},
  volume  = {61},
  pages   = {012102},
  year    = {2020}
}

@book{Newton1982,
  author    = {Newton, R. G.},
  title     = {Scattering Theory of Waves and Particles},
  edition   = {2nd},
  publisher = {Springer},
  address   = {New York},
  year      = {1982}
}

@book{Taylor1972,
  author    = {Taylor, J. R.},
  title     = {Scattering Theory: The Quantum Theory of Nonrelativistic Collisions},
  publisher = {Wiley},
  address   = {New York},
  year      = {1972}
}

@book{Messiah1961,
  author    = {Messiah, A.},
  title     = {Quantum Mechanics},
  publisher = {North-Holland},
  address   = {Amsterdam},
  year      = {1961}
}

@book{Flugge1999,
  author    = {Fl{\"u}gge, S.},
  title     = {Practical Quantum Mechanics},
  publisher = {Springer},
  address   = {Berlin},
  year      = {1999}
}

@book{MorseFeshbach1953,
  author    = {Morse, P. M. and Feshbach, H.},
  title     = {Methods of Theoretical Physics},
  publisher = {McGraw-Hill},
  address   = {New York},
  year      = {1953}
}

@book{ReedSimon3,
  author    = {Reed, M. and Simon, B.},
  title     = {Methods of Modern Mathematical Physics. {III}: Scattering Theory},
  publisher = {Academic Press},
  address   = {New York},
  year      = {1979}
}

@book{Szego1975,
  author    = {Szeg{\H o}, G.},
  title     = {Orthogonal Polynomials},
  edition   = {4th},
  series    = {Colloquium Publications},
  volume    = {23},
  publisher = {American Mathematical Society},
  address   = {Providence, RI},
  year      = {1975}
}

@book{Chihara1978,
  author    = {Chihara, T. S.},
  title     = {An Introduction to Orthogonal Polynomials},
  publisher = {Gordon and Breach},
  address   = {New York},
  year      = {1978}
}

@book{Ismail2005,
  author    = {Ismail, M. E. H.},
  title     = {Classical and Quantum Orthogonal Polynomials in One Variable},
  publisher = {Cambridge University Press},
  address   = {Cambridge},
  year      = {2005}
}

@book{Koekoek2010,
  author    = {Koekoek, R. and Lesky, P. A. and Swarttouw, R. F.},
  title     = {Hypergeometric Orthogonal Polynomials and Their $q$-Analogues},
  publisher = {Springer},
  address   = {Berlin},
  year      = {2010}
}

@book{DLMF,
  editor    = {Olver, F. W. J. and Lozier, D. W. and Boisvert, R. F. and Clark, C. W.},
  title     = {{NIST} Handbook of Mathematical Functions},
  publisher = {Cambridge University Press},
  address   = {Cambridge},
  year      = {2010}
}

@book{AbramowitzStegun1964,
  editor    = {Abramowitz, M. and Stegun, I. A.},
  title     = {Handbook of Mathematical Functions},
  publisher = {National Bureau of Standards},
  address   = {Washington, DC},
  year      = {1964}
}

@book{GradshteynRyzhik2007,
  author    = {Gradshteyn, I. S. and Ryzhik, I. M.},
  title     = {Table of Integrals, Series, and Products},
  edition   = {7th},
  publisher = {Academic Press},
  address   = {Amsterdam},
  year      = {2007}
}

@article{KronigPenney1931,
  author  = {Kronig, R. de L. and Penney, W. G.},
  title   = {Quantum mechanics of electrons in crystal lattices},
  journal = {Proc. R. Soc. London A},
  volume  = {130},
  pages   = {499},
  year    = {1931}
}

@article{Seba1986,
  author  = {{\v S}eba, P.},
  title   = {Some remarks on the $\delta'$-interaction in one dimension},
  journal = {Rep. Math. Phys.},
  volume  = {24},
  pages   = {111},
  year    = {1986}
}

@article{Coutinho1997,
  author  = {Coutinho, F. A. B. and Nogami, Y. and Perez, J. F.},
  title   = {Generalized point interactions in one-dimensional quantum mechanics},
  journal = {J. Phys. A},
  volume  = {30},
  pages   = {3937},
  year    = {1997}
}

@article{CheonShigehara1998,
  author  = {Cheon, T. and Shigehara, T.},
  title   = {Realizing discontinuous wave functions with renormalized short-range potentials},
  journal = {Phys. Lett. A},
  volume  = {243},
  pages   = {111},
  year    = {1998}
}

@article{Cooper1995,
  author  = {Cooper, F. and Khare, A. and Sukhatme, U.},
  title   = {Supersymmetry and quantum mechanics},
  journal = {Phys. Rep.},
  volume  = {251},
  pages   = {267},
  year    = {1995}
}

@article{YamaniReinhardt1975,
  author  = {Yamani, H. A. and Reinhardt, W. P.},
  title   = {{$L^2$} discretization of the continuum: Radial kinetic energy and the {C}oulomb {H}amiltonian},
  journal = {Phys. Rev. A},
  volume  = {11},
  pages   = {1144},
  year    = {1975}
}

@article{AlhaidariYamaniAbdelmonem2001,
  author  = {Alhaidari, A. D. and Yamani, H. A. and Abdelmonem, M. S.},
  title   = {Relativistic {$J$}-matrix theory of scattering},
  journal = {Phys. Rev. A},
  volume  = {63},
  pages   = {062708},
  year    = {2001}
}

@article{BethePeierls1935,
  author  = {Bethe, H. and Peierls, R.},
  title   = {Quantum theory of the diplon},
  journal = {Proc. R. Soc. London A},
  volume  = {148},
  pages   = {146},
  year    = {1935}
}

@article{HuangYang1957,
  author  = {Huang, K. and Yang, C. N.},
  title   = {Quantum-mechanical many-body problem with hard-sphere interaction},
  journal = {Phys. Rev.},
  volume  = {105},
  pages   = {767},
  year    = {1957}
}

@book{DemkovOstrovskii1988,
  author    = {Demkov, Yu. N. and Ostrovskii, V. N.},
  title     = {Zero-Range Potentials and Their Applications in Atomic Physics},
  publisher = {Plenum Press},
  address   = {New York},
  year      = {1988}
}

@article{Olshanii1998,
  author  = {Olshanii, M.},
  title   = {Atomic scattering in the presence of an external confinement and a gas of impenetrable bosons},
  journal = {Phys. Rev. Lett.},
  volume  = {81},
  pages   = {938},
  year    = {1998}
}

@article{Chin2010,
  author  = {Chin, C. and Grimm, R. and Julienne, P. and Tiesinga, E.},
  title   = {Feshbach resonances in ultracold gases},
  journal = {Rev. Mod. Phys.},
  volume  = {82},
  pages   = {1225},
  year    = {2010}
}

@article{LiebLiniger1963,
  author  = {Lieb, E. H. and Liniger, W.},
  title   = {Exact analysis of an interacting {B}ose gas. {I}. {T}he general solution and the ground state},
  journal = {Phys. Rev.},
  volume  = {130},
  pages   = {1605},
  year    = {1963}
}

@article{Yang1967,
  author  = {Yang, C. N.},
  title   = {Some exact results for the many-body problem in one dimension with repulsive delta-function interaction},
  journal = {Phys. Rev. Lett.},
  volume  = {19},
  pages   = {1312},
  year    = {1967}
}

@article{Paredes2004,
  author  = {Paredes, B. and Widera, A. and Murg, V. and Mandel, O. and F{\"o}lling, S. and Cirac, I. and Shlyapnikov, G. V. and H{\"a}nsch, T. W. and Bloch, I.},
  title   = {Tonks--{G}irardeau gas of ultracold atoms in an optical lattice},
  journal = {Nature},
  volume  = {429},
  pages   = {277},
  year    = {2004}
}

@article{Kinoshita2004,
  author  = {Kinoshita, T. and Wenger, T. and Weiss, D. S.},
  title   = {Observation of a one-dimensional {T}onks--{G}irardeau gas},
  journal = {Science},
  volume  = {305},
  pages   = {1125},
  year    = {2004}
}

@article{Bloch2008,
  author  = {Bloch, I. and Dalibard, J. and Zwerger, W.},
  title   = {Many-body physics with ultracold gases},
  journal = {Rev. Mod. Phys.},
  volume  = {80},
  pages   = {885},
  year    = {2008}
}

@article{Raman1999,
  author  = {Raman, C. and K{\"o}hl, M. and Onofrio, R. and Durfee, D. S. and Kuklewicz, C. E. and Hadzibabic, Z. and Ketterle, W.},
  title   = {Evidence for a critical velocity in a {B}ose-{E}instein condensed gas},
  journal = {Phys. Rev. Lett.},
  volume  = {83},
  pages   = {2502},
  year    = {1999}
}

@article{EngelsAtherton2007,
  author  = {Engels, P. and Atherton, C.},
  title   = {Stationary and nonstationary fluid flow of a {B}ose-{E}instein condensate through a penetrable barrier},
  journal = {Phys. Rev. Lett.},
  volume  = {99},
  pages   = {160405},
  year    = {2007}
}

@article{ShenFan2007,
  author  = {Shen, J.-T. and Fan, S.},
  title   = {Strongly correlated multiparticle transport in one dimension through a quantum impurity},
  journal = {Phys. Rev. A},
  volume  = {76},
  pages   = {062709},
  year    = {2007}
}

@article{Roy2017,
  author  = {Roy, D. and Wilson, C. M. and Firstenberg, O.},
  title   = {Colloquium: Strongly interacting photons in one-dimensional continuum},
  journal = {Rev. Mod. Phys.},
  volume  = {89},
  pages   = {021001},
  year    = {2017}
}

@article{ABA2009,
  author  = {Alhaidari, A. D. and Bahlouli, H. and Abdelmonem, M. S.},
  title   = {{$J$}-matrix method of scattering in one dimension: The nonrelativistic theory},
  journal = {Annals of Physics},
  volume  = {324},
  pages   = {2561--2578},
  year    = {2009},
  doi     = {10.1016/j.aop.2009.08.001}
}

\end{document}